\documentclass{aa}

\usepackage{graphicx}
\usepackage{xcolor}
\usepackage{txfonts}
\usepackage{hyperref}
\hypersetup{colorlinks=true, allcolors=teal}

\setcitestyle{notesep={}}
\usepackage{comment}
\usepackage{relsize}
\usepackage{textcomp}
\usepackage{upgreek}
\usepackage{amsmath}
\usepackage{amssymb}
\usepackage{calrsfs}
\usepackage{afterpage}
\usepackage{float}
\usepackage{makecell}
\usepackage[T1]{fontenc}
\usepackage{comment}

\newcommand{\ciimu}{\lbrack C{\small\,II}\rbrack\,158\,$\mu$m}

\newcommand{\oiii}{\lbrack O{\small\,III}\rbrack}
\newcommand{\oiiiau}{\lbrack O{\small\,III}\rbrack\ensuremath{\lambda}4363}
\newcommand{\oii}{\lbrack O{\small\,II}\rbrack}
\newcommand{\oi}{\lbrack O{\small\,I}\rbrack}
\newcommand{\sii}{\lbrack S{\small\,II}\rbrack}
\newcommand{\nii}{\lbrack N{\small\,II}\rbrack}
\newcommand{\neiii}{\lbrack Ne{\small\,III}\rbrack}
\newcommand{\lya}{Ly\ensuremath{\alpha}}
\newcommand{\civ}{C{\small\,IV}}

\newcommand{\ha}{H\ensuremath{\alpha}}
\newcommand{\hb}{H\ensuremath{\beta}}
\newcommand{\hg}{H\ensuremath{\gamma}}
\newcommand{\hd}{H\ensuremath{\delta}}
\newcommand{\he}{H\ensuremath{\varepsilon}}
\newcommand{\nv}{N{\small\,V}}
\newcommand{\hei}{He{\small\,I}}
\newcommand{\heii}{He{\small\,II}}
\newcommand{\mgii}{Mg{\small\,II}}
\newcommand{\feii}{Fe{\small\,II}}

\def\lsim{\mathrel{\rlap{\lower 3pt \hbox{$\sim$}} \raise 2.0pt \hbox{$<$}}}
\def\gsim{\mathrel{\rlap{\lower 3pt \hbox{$\sim$}} \raise 2.0pt \hbox{$>$}}}

\def\msun{M_{\rm \odot}}

\def\kms{{\rm km}\,{\rm s}^{-1}}

\def\Lbol{L_{\mathrm{bol}}}
\def\Ledd{L_{\mathrm{Edd}}}
\def\Lwav{L_{\mathrm{5100\,\AA}}}
\def\mbh{M_{\mathrm{BH}}}

\def\Eratio{\lambda_{\mathrm{Edd}}}

\defcitealias{Loiacono2024}{Paper~I}
\defcitealias{Decarli2024}{Paper~II}
\defcitealias{BorosonGreen92}{BG92}
\defcitealias{Park2022}{P22}
\usepackage{orcidlink}
\begin{document}

\authorrunning{Protušová et al.}
\titlerunning{The high-$z$ optical main sequence of quasars.}

\title{
An Aether survey exploration of the quasar main sequence:\newline 
under-representation of massive, slow accretors at Cosmic Dawn
}
\author{Klaudia Protušová\inst{1}\orcidlink{0009-0008-2205-7725}, 
Emanuele P. Farina\inst{2,3}\orcidlink{0009-0008-2205-7725},
Sarah E. I. Bosman\inst{1,4}\orcidlink{0000-0001-8582-7012}, 
Roberto Decarli\inst{3}\orcidlink{0000-0002-2662-8803},
Anniek J. Gloudemans\inst{2}\orcidlink{0009-0009-8274-441X},
Eduardo Ba{\~n}ados\inst{4}\orcidlink{0000-0002-2931-7824},
Aaron J. Barth\inst{5}\orcidlink{0000-0002-3026-0562},
Manuela Bischetti\inst{6,7}\orcidlink{0000-0002-4314-021X},
Frederick B. Davies\inst{4}\orcidlink{0000-0003-0766-2499},
Xiaohui Fan\inst{8}\orcidlink{0000-0003-3310-0131},
Simona Gallerani\inst{9}\orcidlink{0000-0002-7200-8293}, 
Radha Gharapurkar\inst{10}\orcidlink{0009-0007-8710-4580},
Chiara Mazzucchelli\inst{11}\orcidlink{0000-0002-5941-5214},
Silvia Onorato\inst{2}\orcidlink{0009-0009-1715-4157},
Jan-Torge Schindler\inst{10}\orcidlink{0000-0002-4544-8242},
Feige Wang\inst{12}\orcidlink{0000-0002-7633-431X},
Jinyi Yang\inst{12}\orcidlink{0000-0001-5287-4242}
}
\institute{Institute for Theoretical Physics, Heidelberg University, Philosophenweg 12, D–69120, Heidelberg, Germany 
\and
Gemini Observatory, NSF’s NOIRLab, 670 N A’ohoku Place, HI-96720, Hilo, HI, USA 
\and
INAF – Osservatorio di Astrofisica e Scienza dello Spazio di Bologna, via Gobetti 93/3, I-40129 Bologna, Italy 
\and
Max Planck Institut für Astronomie, Königstuhl 17, D-69117 Heidelberg, Germany 
\and
Department of Physics and Astronomy, 4129 Frederick Reines Hall, University of California, Irvine, CA, 92697-4575, USA 
\and
Dipartimento di Fisica ”Enrico Fermi”, Università di Pisa, Largo Bruno Pontecorvo 3, Pisa, I-56127, Italy 
\and
INAF - Osservatorio Astronomico di Trieste, Via G. B. Tiepolo 11, I-34143 Trieste, Italy \and
Steward Observatory, University of Arizona, 933 North Cherry Avenue, Rm. N204 Tucson, AZ 85721-0065, USA
\and
Scuola Normale Superiore, Piazza dei Cavalieri 7, 56126 Pisa, Italy 
\and
Hamburger Sternwarte, University of Hamburg, Gojenbergsweg 112, D-21029 Hamburg, Germany \and
Instituto de Estudios Astrofísicos, Facultad de Ingeniería y Ciencias, Universidad Diego Portales, Avenida Ejercito Libertador 441, Santiago, Chile 
\and
Department of Astronomy, University of Michigan, 1085 S. University Ave., Ann Arbor, MI 48109, USA
}

\date{\today}
\abstract{

The presence of quasars hosting billion-solar-mass supermassive black holes in the first billion years after the Big Bang challenges the notion of Eddington-limited accretion. To shed light on the evolution of quasar feeding mechanisms, we study the position of early quasars on the ``Eigenvector 1'' (EV1) relation, a powerful tool for population-wide diagnostics of quasar accretion properties. We present the first statistical study of the accretion properties of 200 high-redshift quasars ($5.6\leq z\leq6.9$) across a wide luminosity range ($-22\,\mathrm{mag} \lesssim M_\mathrm{1450} \lesssim -28\,\mathrm{mag}$) observed by the \textit{Aether} JWST survey program. In stark contrast to low-redshift samples, we find that correlation between the full width at half maximum (FWHM) of the broad \hb{} line and the relative strength of Fe\,{\tiny II} vanishes at $z\geq5.6$. This surprising result is due to a distinct lack of massive, slowly accreting Population B quasars which would otherwise populate the weak Fe\,{\tiny II}/broad \hb{} corner of the EV1 plane; while $43\pm4\%$ of luminosity-matched low-redshift quasars are classified as Population B, this drops to $10\pm2\%$ for our $z\geq5.6$ sample. This decline towards higher redshift suggests an evolutionary scenario wherein quasars in the first billion years are almost exclusively in their ``first'' active phase at the time of the observation. The lack of a Population B may help explain puzzling changes observed in the statistical properties of early quasars, such as faster broad line outflows.
}
\maketitle
\nolinenumbers
\section{Introduction}\label{sec:intro}

Quasars represent the most luminous class of active galactic nuclei (AGN), powered by accretion onto supermassive black holes (SMBHs) at the centers of galaxies. Observations of AGN across the electromagnetic spectrum reveal a wide variety of spectral features, leading to the historical distinction into two separate classes: type 1 (showing broad emission lines in their spectra), and type 2 (lacking broad lines) Seyfert galaxies \citep{Khachikian1974}. The discovery of broad lines in the polarized spectrum of a type 2 Seyfert galaxy, which were not present in the visible light \citep{Antonucci1985}, led to the development of a unification model which would explain their vast diversity through a singular physical object \citep[e.g.,][]{Antonucci1993,Urry1995,Netzer2015,Inayoshi2020}. 

Due to their high luminosity, quasars have been discovered and observed deep into the first billion years after the Big Bang at $z\geq5.5$. Dedicated surveys using high-resolution spectroscopy have compiled large datasets regarding the rest-frame UV properties of these quasars \citep[e.g.,][]{Fan2001,Fan2003,Fan2006,Venemans2007,Venemans2013,Willott2007,Willott2010discovery,Mortlock2011,Wu2015,Banados2016,Shen2019,Banados2019Pisco,Jiang2016,Matsuoka2016,Mazzucchelli2017,Matsuoka2018,Matsuoka2019,Pons2019,Reed2019,Yang2019z65,Schindler2020,Onoue2020,WangFeige2020z7,WangFeige2021,Farina2022,Yang2023}. These datasets show that quasars in the early Universe already host $\mbh\sim10^9\,\msun$ BHs \citep[e.g.,][]{Banados2018,WangFeige2021,Farina2022,Yang2023, Bosman2025}, and contain metal-enriched gas in their broad line regions \citep[BLRs; e.g.,][]{Schindler2020,Onoue2020, Yang2021, Lai2022}. These properties and the composite UV spectra of high-$z$ quasars (namely the spectral slope, and strength and width of the emission lines) do not evolve significantly with redshift, when compared to low and intermediate redshifts \citep[$0.04\leq z\leq4.79$; e.g.,][]{VandenBerk2001, Barth2003, Shen2019,Yang2021}. 

Despite the similar spectral energy distribution between low- and high-$z$ quasars, other properties show meaningful evolution with increasing redshift. The fraction of Broad Absorption Line (BAL) quasars in the population of luminous quasars increases by $\sim25\%$ from $z\sim2-4$ to $z\sim6$ \citep{Yang2021,Bischetti2022} with their velocity and width also increasing at $z\geq4.5$ \citep{Bischetti2023}. The fraction of quasars with weak \civ{} emission lines also rises in $z\geq5.6$ populations, when compared to their SDSS counterparts \citep[e.g.,][]{Banados2014,Banados2016, Shen2019}. Lastly, reionisation-era quasars show increased blueshift of the broad \civ{}$\lambda1548$ line relative to low-ionization lines \citep[e.g.,][]{Venemans2016, Mazzucchelli2017, Meyer2019,Schindler2020,Yang2021}. Even though the faster outflow velocities in the early Universe point towards higher accretion rates \citep{Baskin2005,Coatman2016}, statistical evidence shows only a mild increase in the measured Eddington ratio $\Eratio$ ($=\Lbol/\Ledd$, where $\Ledd$ is the Eddington luminosity) of high-$z$ quasars \citep{Farina2022}, but see \citealp{Takahashi2024, Yang2021} for significant increase in $\Eratio$ with outflow velocity.

Studies focusing on X-ray emission of $z\sim6$ quasars are now challenging the seeming non-evolution of accretion-disk mechanisms in the early Universe. Studies by e.g., \cite{Moretti2014,Page2014,Banados2018XRay,Vito2019,Connor2021,WangFeige2021XRay, Zappacosta2023} showcase a steeper mean hard X-ray photon index $\Gamma_\mathrm{hard}\gtrsim2.1$ for quasars at $z>6$. This value is significantly higher than the average hard X-ray photon index of $\Gamma_\mathrm{hard} = 1.92^{+0.09}_{-0.08}$ for luminous quasars at $1.5\leq z \leq 4.5$ \citep{Just2007} and up to $z\sim6$ \citep[$\Gamma_\mathrm{hard} = 1.92^{+0.28}_{-0.27}$; ][]{Nanni2017}. Additionally, \cite{Tortosa2024} found a significant, positively-correlated relation between $\Gamma_\mathrm{hard}$ and the \civ{} blueshift in $z>6$ quasars. The steepening of the hard X-ray photon index, as well as its correlation with \civ{} outflows, suggests that in luminous high-$z$ quasars, SMBHs primarily grow via faster accretion onto the SMBH than the low-$z$ counterparts \citep[e.g.,][]{WangFeige2021XRay, Zappacosta2023, Tortosa2024}. 

With the increased number of discovered and observed quasars in the early Universe, it is now imperative to explore the possible evolution of their accretion properties via a population-wide diagnostic. One such analysis can be conducted via the four dimensional eigenvector 1 (4DE1) formalism. The 4DE1 formalism marks the overarching empirical arrangement of quasar spectra in a four dimensional correlation space. The optical components of the 4DE1 formalism (E1), were first discovered by \cite{BorosonGreen92} who applied a principal component analysis (PCA) to the spectra of 87 quasars from the Palomar-Green sample \citep{Schmidt1983} in an attempt to explain and characterize the systematic trends observed among them. Through the orientation of the first principal component (also called eigenvector 1, E1 or EV1), they established a tight anti-correlation between the relative strength of the broad iron emission (equivalent width (EW) measured in the rest-frame wavelength range of 4434\,\AA{} and 4684\,\AA{}; $R_\mathrm{\feii} =$ EW(\feii{})/EW(\hb{})) and the EW of the \oiii{}$\lambda5008$ emission line, as well as the full width at half maximum (FWHM) of the broad \hb{} emission line. Since the broadening of the Balmer lines arises due to the projected virial motion of gas in the BLR onto the line-of-sight plane, it can be used to estimate BH mass $\mbh$, and viewing angle of the BLR \citep[e.g.,][]{Collin-Souffrin1988,Small1992,Marziani2001,Shen2014,Panda2019}. Combined with the continuum luminosity, it also enables an estimate of $\Eratio$. $R_\mathrm{\feii}$ traces the ionization state, column density, and the electron density of the ionized gas in the BLR \citep{Ferland2009,Panda2020}. The 4DE1 formalism is completed by the soft X-ray photon index $\Gamma_\mathrm{soft}$, which traces the accretion disk and Compton-think X-ray emission, and centroid shift of \civ{}$\lambda1549$, mapping the velocity field of the high-ionizaion line BLR \citep{Sulentic2000b,Sulentic2000a,Marziani2001,Grupe2004,Sulentic2007, Shen2014}.

The distribution of quasars with luminosity of $\log_{10}\Lbol/\mathrm{erg\,s^{-1}}\leq47$\,erg\,s$^{-1}$ at redshift $z \leq 0.7$ in the optical plane of the 4DE1 formalism, (namely $R_\mathrm{\feii}$ and FWHM(\hb{})) defines the quasar main sequence \citep[MS; e.g.,][]{Sulentic2000b, Marziani2001, Zamfir2010, Shen2014, Wolf2020}. 
The quasar MS defines two distinct quasar populations -- Population A and Population B. 
Population A describes quasars with FWHM(\hb{}) narrower than $\leq4000$\,km\,s$^{-1}$ with wide ranges of \feii{} strengths and is characterized by high accretion rates \citep[$\Eratio\approx0.2-1$;][]{Marziani2014}. Population A also encompasses the previously defined class of narrow-line Seyfert 1 galaxies (NLSy1; FWHM(\hb{})$\,\leq2000$\,km\,s$^{-1}$). Population B showcases wide FWHM(\hb{}), with lower relative \feii{} strength ($R_\mathrm{\feii} \leq 1$). Quasars in population B have higher $\mbh$ and accrete at lower rates ($\Eratio\approx 0.01-0.2$) than Population A. Each population is divided into multiple subclasses, resulting in a grid of bins in FWHM(\hb{}) and $R_\mathrm{\feii}$. Spectral subclasses of A1, A2, A3, A4 are defined with increasing $R_\mathrm{\feii}$ in interval bins of $\Delta R_\mathrm{\feii} = 0.5$. Classes A3 and A4 ($R_\mathrm{\feii}>1$) create a subclass of extreme accretors, also named Pop xA. This class showcases extreme outflows in high-ionization lines, and a prominent blueshifted broad component in the Balmer lines, both associated with the BLR. Subclasses B1, B1+, and B1++ are defined with incrementing steps of $\Delta$FWHM(\hb{}) = 4000\,km\,s$^{-1}$. For a comprehensive overview of the quasar MS, and deeper insight into the physical differences between the two populations, we point the reader to \cite{Marziani2018, Marziani2025}.


Utilizing the 4DE1 formalism to analyze the accretion properties of quasar populations at $z\geq5.5$, however, faces many difficulties. Though the rest-frame UV properties of high-$z$ quasars, especially the \civ{} blueshift, have been extensively studied \citep[e.g.,][]{Venemans2016,Mazzucchelli2017,Meyer2019,Schindler2020,Yang2021}, observations of the $\Gamma_\mathrm{soft}$, $R_\mathrm{\feii}$ and FWHM(\hb{}) have been notoriously difficult. With the current available instruments, we can only observe the hard photon X-ray index of the brightest quasars in the early Universe \citep{Vito2019,Jin2026}. Before the launch of the James Webb Space Telescope (JWST) the rest-frame optical wavelengths of $z\gtrsim5$ quasars were inaccessible due to the contamination from telluric absorption, highlighting the need for powerful space-based near-infrared spectrographs. The first dedicated quasar programs, such as PID 1554 (P.I. Roberto Decarli), PID 1764 (P.I. Xiaohui Fan), PID 2078 (P.I. Feige Wang), PID 3428 (P.I. Weizhe Liu), allowed to map the position of 37 quasars at $z\gtrsim6.5$ in the optical EV1 plane \citep{Yang2023,Loiacono2024, Liu2025,Wolf2026}. These results, unfortunately, do not have the statistical power needed to determine whether the quasar MS differs from the one established at $z\leq0.7$, and highlights the need for a larger and more robust sample.


In this paper, we explore the optical MS formalism using the high signal-to-noise (SNR) rest-frame optical spectra of quasars in the JWST \textit{Aether} survey\footnote{\url{https://emastro.github.io/aether/}} in the redshift range of $5.6 \leq z \leq 6.9$ -- the largest dataset of high-$z$ quasar optical spectra to date. The sample consists of 206 sources, 
increasing the sample of quasars which are studied for their EV1 properties at $z\geq5.6$ by a factor of $\sim 20$. The \textit{Aether} sources span monochromatic absolute magnitudes at $1450$\,\AA{} in the range $-22\,\mathrm{mag} \lesssim M_\mathrm{1450} \lesssim -28\,\mathrm{mag}$, thus sampling both the bright-- and faint--end of the quasar luminosity function at these redshifts \citep[e.g.,][]{Schindler2023, Matsuoka2023}. We perform a statistical analysis of the measured spectral optical features, using correlation matrices and PCA. This approach allows us to investigate whether the same physical properties which govern the quasar diversity at low $z$, namely $\mbh$ and $\Eratio$, are responsible for similar trends in the early Universe. 

The structure of this paper is as follows. In Section \ref{sec:data}, we describe the JWST/NIRSpec data of the \textit{Aether} sample and the reduction pipeline. The complete spectral fitting routine and analysis is presented in Section \ref{sec:fit}. In Section \ref{sec:statistics}, we present the statistical analysis of the high-$z$ quasar sample. We discuss the results and implications of the main sequence in the early universe in Section \ref{sec:ms}. Throughout this paper, we assume flat $\Lambda$CDM cosmology with $\Omega_m=0.3$, $\Omega_\Lambda = 0.7$ and Hubble constant $H_0 = 70$\,km\,s$^{-1}$\,Mpc$^{-1}$. 

\section{Data}\label{sec:data}
The spectral data in this work are part of the cycle 3 JWST snap-shot survey program \textit{Aether} (PID 5645, P.I. Emanuele Paolo Farina), which observed 204 quasars at $5.6 \leq z \leq 6.9$, including two quasar pairs \citep{Matsuoka2023, Onorato2026}. These quasars were selected from a parent sample, which consists of all $z\geq5.6$ quasars known at the time of the proposal writing \citep[i.e., 2024; see][]{Fan2023}. Since the \textit{Aether} targets were predominantly selected based on the availability in the Long Range Plan JWST scheduling, the resulting quasar sample is not expected to showcase any additional selection effects, which are not inherent to the parent sample of high-$z$ quasars.

The observations were conducted with the NIRSpec/IFU mode paired with the F290LP filter and high-resolution grating G395H, covering an area of $3\arcsec\times3\arcsec$. The resulting spectra cover wavelength ranges of $2.87-5.27\,\mu$m with $R\sim2700$, and include a gap between the NRS1 and NRS2 detectors in spectral regions of $3.98-4.1\,\mu$m, with slight variations depending on the IFU virtual slit\footnote{\url{https://jwst-docs.stsci.edu/jwst-near-infrared-spectrograph/nirspec-operations/nirspec-ifu-operations/nirspec-ifu-wavelength-ranges-and-gaps}}. The quasars were observed using the \texttt{NRSIRS2} readout pattern with nine groups, one integration per exposure, and four small cycling dither patterns. Using this setup, each quasar is observed with a total effective on-source time of 45 minutes.


The data were reduced using the standard STScI JWST pipeline\footnote{\url{https://jwst-pipeline.readthedocs.io/en/stable/}} with additional custom steps outlined in the data reduction procedure of \cite{Loiacono2024} and \cite{Decarli2024}. This reduction includes the standard three-stage reduction process, including corrections at the detector-level, individual exposure assembly into calibrated spectral data cubes, and a final stacking of dithered exposures into a singular data cube with a spatial element of $0.1\arcsec\times0.1\arcsec$. The detailed description of the sample selection, survey, and reduction process will be provided in Farina et al. in prep. and Decarli et al. in prep. 

We extract the 1D spectrum from the final data cubes using a circular 0.3\arcsec (3 pixels) aperture centered on the position of each quasar, determined via a collapsed data cube along the spectral axis. The chosen radius minimizes contamination from the background, and ensures that the NIRSpec PSF is properly sampled. We estimate and subtract the local background in a central annulus of between 1\arcsec and 1.5\arcsec ($10 - 15$ pixels) and correct for aperture flux losses using the wavelength-dependent correction defined in \cite{Loiacono2024}. 

\section{Spectral analysis}\label{sec:fit}
We fit each individual quasar spectrum with a combination of continuum and emission line models using the python package \texttt{Sculptor}\footnote{\url{https://sculptor.readthedocs.io/en/latest/}} \citep{Schindler2022}. Each spectrum is perturbed on a pixel-by-pixel basis within a Gaussian distribution with a standard deviation equal to the flux error and re-fitted with the same model 1000 times. The reported fitted spectral parameters and associated physical properties are calculated as the median value of all resampled fits. The lower and upper $1\sigma$ uncertainties are calculated as the 16\% and 84\% percentile deviations. Where possible, the initial redshift value is set to the redshift of the \ciimu{} (45 objects) or CO (6–5) transition (2 objects) emission line collected in \cite{Fan2023} or presented in \cite{DOdorico2023,Wang2024,Decarli2025}. In their absence, we use the values derived from the \mgii{}$\lambda2798$ line as reported in \cite{DOdorico2023} or compiled in \cite{Fan2023} (29 objects). All remaining objects have redshift measurements based on the \lya{}, \nv{}$\lambda1240$, \civ{} emission line or via template fitting. Since the estimated redshift using these methods showcases large uncertainties ($\Delta z\sim 0.05$), we use the previously reported redshifts to locate the \ha{} line, and use its peak flux density to determine its corresponding redshift. We opt to use the \ha{} line instead of the \oiii{} due to its low detection (SNR $\leq3$) in some objects. All measured spectral properties of our quasar sample, such as continuum luminosity at $\lambda = 5100$\,\AA{}, line fluxes, rest-frame EWs, etc.\ will be provided in digital format with the columns listed in Table \ref{tab:catalog_columns}. A set of final extracted spectrum examples and their fits, which showcase the diversity of the \textit{Aether} sample in redshift, luminosity and \feii{} strength are shown in Figure \ref{fig:quasar example}.

\begin{figure*}[t]
    \includegraphics[width=0.92\textwidth]{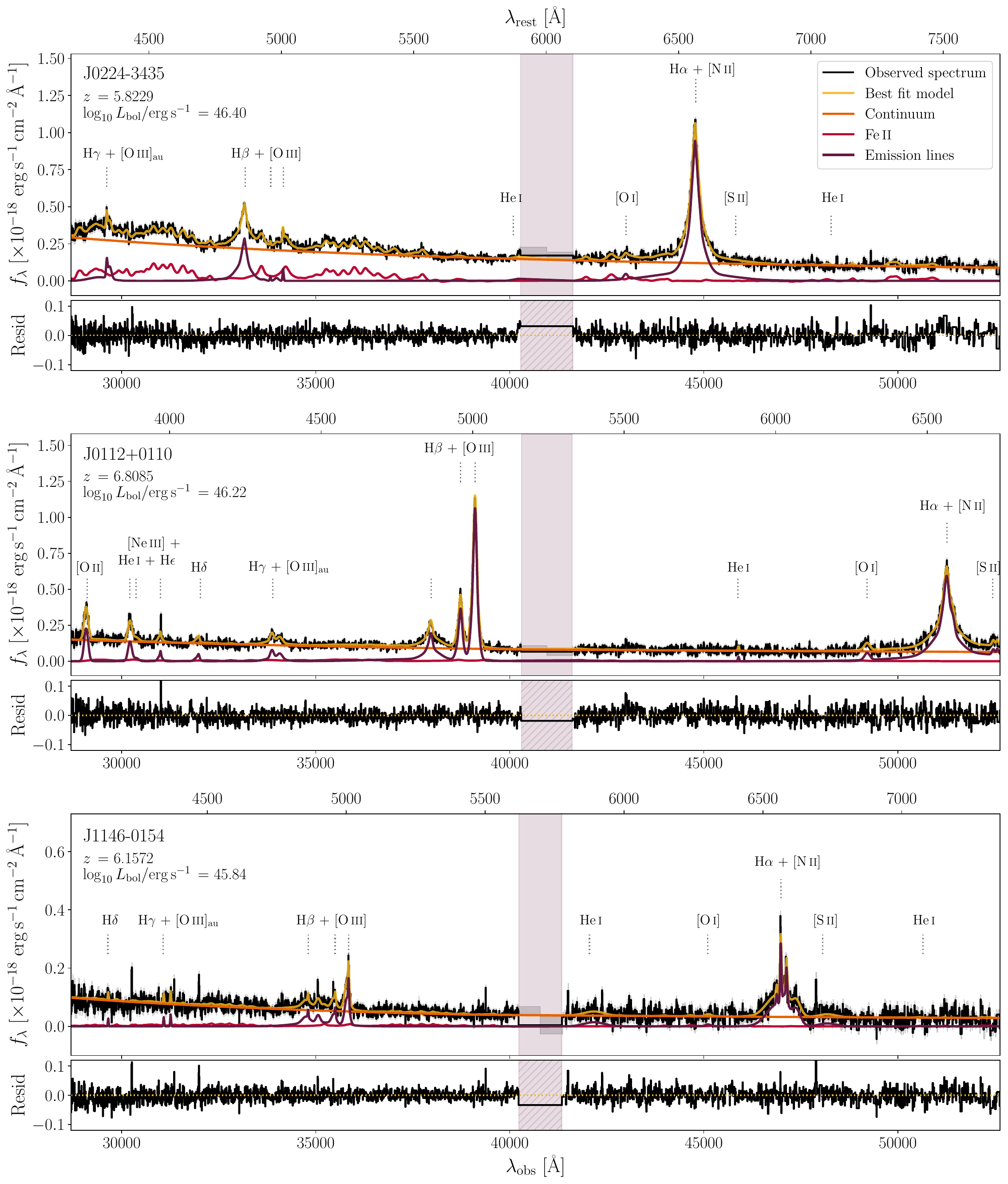}
    \centering
    \caption{Example extracted JWST/NIRSpec IFU spectra from the \textit{Aether} quasar sample, showcasing the diversity of the observed objects in redshift, luminosity, and Fe\,{\tiny II} strength. From top to bottom: J0224-3435 (lowest redshift in our sample; $z = 5.8229$), J112-0110 (highest redshift in our sample; $z = 6.805$), J1146-0154 (low $\Lbol$; $\log_{10}\Lbol/\mathrm{erg\,s^{-1}}=45.84$), J2020-6215 (high $\Lbol$; $\log_{10}\Lbol/\mathrm{erg\,s^{-1}}=47.73$), P201+57 (Fe\,{\tiny II} weak; $R_\mathrm{Fe\,II} < 10^{-3}$), and J1429+5447 (Fe\,{\tiny II} strong; $R_\mathrm{Fe\,II} = 3.8$). The best fit (yellow) - comprising of a power-law (orange) continuum, Fe\,{\tiny II} pseudo-continuum modeled with \citetalias{BorosonGreen92} Fe\,{\tiny II} template (pink), and narrow + broad emission lines (purple). The residuals are shown in the bottom panels.}
    \label{fig:quasar example}
\end{figure*}

\begin{figure*}[t]
    \includegraphics[width=0.92\textwidth]{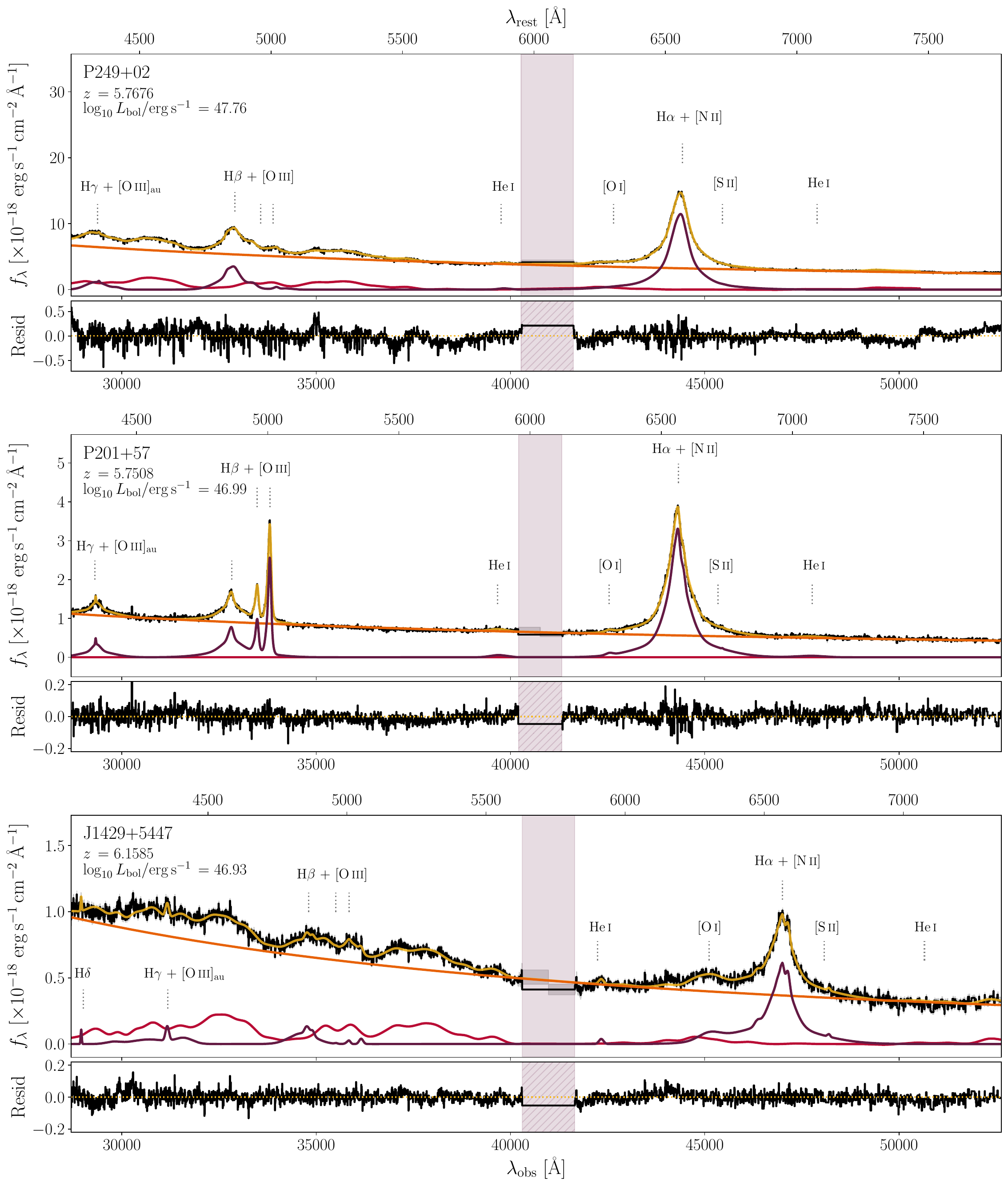}
    \addtocounter{figure}{-1} 
    \centering
    \caption{continued}
    \label{fig:quasar example}
\end{figure*}

\begin{table*}[t]
\caption{Summary of the columns provided in the \textit{Aether} quasar catalog, containing the measured and derived spectral properties.}
\label{tab:catalog_columns}
\centering
\setlength{\tabcolsep}{6pt}
\renewcommand{\arraystretch}{1.1}
\begin{tabular}{lll}
\hline\hline
Column Name & Unit & Description \\
\hline\hline
name & -- & Object designation from previous surveys. \\
RA & [degrees] &  Right ascension (J2000). \\
DEC & [degrees] &  Declination (J2000). \\
5100\_Lwav & [erg\,s$^{-1}$\,\AA$^{-1}$] & Continuum luminosity density at $\lambda_{\rm rest}=5100$\,\AA. \\
e\_5100\_Lwav & [erg\,s$^{-1}$\,\AA$^{-1}$] & Lower uncertainty of 5100\_Lwav. \\
E\_5100\_Lwav & [erg\,s$^{-1}$\,\AA$^{-1}$] & Upper uncertainty of 5100\_Lwav. \\
<LINE>\_z & -- & Best-fit redshift of an emission line. \\
e\_<LINE>\_z & -- & Lower uncertainty of <LINE>\_z. \\
E\_<LINE>\_z & -- & Upper uncertainty of <LINE>\_z. \\
<LINE>\_EW & [\AA] & The best-fit EW of an emission line. \\
e\_<LINE>\_EW & [\AA] & Lower uncertainty of <LINE>\_EW. \\
E\_<LINE>\_EW & [\AA] & Upper uncertainty of <LINE>\_EW. \\
<LINE>\_FWHM & [km\,s$^{-1}$] & The best-fit FWHM of an emission line. \\
e\_<LINE>\_FWHM & [km\,s$^{-1}$] & Lower uncertainty of e\_<LINE>\_FWHM. \\
E\_<LINE>\_FWHM & [km\,s$^{-1}$] & Upper uncertainty of e\_<LINE>\_FWHM.\\
<LINE>\_flux & [erg\,s$^{-1}$\,cm$^{-2}$] & The best-fit integrated flux of an emission line.\\
e\_<LINE>\_flux & [erg\,s$^{-1}$\,cm$^{-2}$] & Lower uncertainty of <LINE>\_flux.\\
E\_<LINE>\_flux & [erg\,s$^{-1}$\,cm$^{-2}$] & Upper uncertainty of <LINE>\_flux.\\
<LINE>\_lum & [erg\,s$^{-1}$] & The best-fit luminosity of an emission line. \\
e\_<LINE>\_flux & [erg\,s$^{-1}$] & Lower uncertainty of <LINE>\_lum.\\
E\_<LINE>\_flux & [erg\,s$^{-1}$] & Upper uncertainty of <LINE>\_lum.\\
Hb\_asymmetry & -- & Asymmetry index of \hb{}. \\
e\_Hb\_asymmetry & -- & Lower uncertainty of Hb\_asymmetry. \\
E\_Hb\_asymmetry & -- & Upper uncertainty of Hb\_asymmetry. \\
Ha\_asymmetry & -- & Asymmetry index of \ha{}. \\
e\_Ha\_asymmetry & -- & Lower uncertainty of Ha\_asymmetry. \\
E\_Ha\_asymmetry & -- & Upper uncertainty of Ha\_asymmetry. \\
OIII\_asymmetry & -- & Asymmetry index of \oiii{}$\lambda5008$. \\
e\_OIII\_asymmetry & -- & Lower uncertainty of OIII\_asymmetry. \\
E\_OIII\_asymmetry & -- & Upper uncertainty of OIII\_asymmetry. \\
\hline
z\_OIII & -- & Quasar redshift measured from the narrow \oiii{} emission lines. \\
e\_z\_OIII & -- & Lower uncertainty of z\_OIII. \\
E\_z\_OIII & -- & Upper uncertainty of z\_OIII. \\
Lbol & [erg\,s$^{-1}$] & Bolometric luminosity derived from $\Lwav$ \citep{Richards2006}. \\
e\_Lbol & [erg\,s$^{-1}$] & Lower uncertainty of Lbol. \\
E\_Lbol & [erg\,s$^{-1}$] & Upper uncertainty of Lbol. \\
MBH\_<REF> & [$M_\odot$] & Derived $\log_{10}\mbh$ using a specific mass estimation relation.\\
e\_MBH\_<REF> & [$M_\odot$] & Lower uncertainty of MBH\_<REF>. \\
E\_MBH\_<REF> & [$M_\odot$] & Upper uncertainty of MBH\_<REF>. \\
Ledd\_<REF> & [erg\,s$^{-1}$] & Derived $\Ledd$ using a specific mass estimation relation. \\
e\_Ledd\_<REF> & [erg\,s$^{-1}$] & Lower uncertainty of Ledd\_<REF>. \\
E\_Ledd\_<REF> & [erg\,s$^{-1}$] & Upper uncertainty of Ledd\_<REF>. \\
lamedd\_<REF> & -- & Derived $\Eratio$ using a specific mass estimation relation. \\
e\_lamedd\_<REF> & -- & Lower uncertainty of lamedd\_<REF>. \\
E\_lamedd\_<REF> & -- & Upper uncertainty of lamedd\_<REF>. \\

\hline
\end{tabular}
\vspace{1ex}
    
{\raggedright \small \textbf{Notes.}~ <LINE> denotes the fitted emission lines as FEII, OII, NEIII3870, HEI3890, NEIII3970, HEPSILON, HDELTA, HGAMMA, OIII4363, HBETA\_N, HBETA\_B, HEI4923, HEI5017, OIII5008\_N, OIII5008\_B, HEI5875, OI6302, HALPHA\_N, HALPHA\_B, NII, SII, and HEI7067. <REF> denotes the specific mass estimation relation as Greene05 \citep{Greene2005}, VP06\_1 and VP06\_2 as Eq. 5 and 6 in \citep{Vestergaard2006}, and DB25 in \citep{DallaBonta2025}. The full catalog is available in machine readable format. \par}\label{tab:properties}

\end{table*}

\subsection{Continuum and \feii{} pseudo-continuum}
We begin by modeling the quasar continuum and the \feii{} emission complex. 
We model the quasar continuum using a simple power-law, and include 
an alternative continuum model described with a broken power-law, which accounts for the difference in observed slopes between disk- or torus-dominated parts of the spectral energy distribution \citep[e.g.,][]{VandenBerk2001}, or due to the contamination from the host galaxy \citep[see e.g.,][]{Shen2011, Loiacono2024}:
\[
f(\lambda) =  
\begin{cases} 
      A\left(\frac{\lambda}{\lambda_\mathrm{break}}\right)^{-\alpha_1}: & \lambda \leq \lambda_\mathrm{break} \\
      A\left(\frac{\lambda}{\lambda_\mathrm{break}}\right)^{-\alpha_2}: & \lambda > \lambda_\mathrm{break}
\end{cases}
\rm{~,}
\]
where $A$ is the normalization, $\alpha_1,~\alpha_2$ are the power-law slopes, and $\lambda_\mathrm{break}$ denotes the break wavelength. We set a uniform prior of 4500\,\AA{} to 5600\,\AA{} for $\lambda_\mathrm{break}$. 


Historically, studies of type 1 AGN employed the canonical empirical \feii{} model from \citet[][; hereafter \citetalias{BorosonGreen92}]{BorosonGreen92}. This template was derived from the NLSy1 galaxy I~Zw~1 with very bright \feii{} emission, covering rest-frame 3700-7480\,\AA{} with an intrinsic FWHM(\feii{}) $\approx900$\,km\,s$^{-1}$. Another empirical \feii{} template based on I~Zw~1 was constructed by \cite{Veron-Cetty2004}, who used an extensive list of emission lines to create a more comprehensive line modeling of I~Zw~1 spectrum. \cite{Kovacevic2010} on the other hand constructed a semi-empirical template, which groups the fifty strongest \feii{} lines and the emission lines from \cite{Veron-Cetty2004} into four groups based on the atomic properties of each transition. All of these models, depend in one way or another on the observed spectrum of I~Zw~1. However, because of its atypical narrow-line emission system \citep{Veron-Cetty2004}, atypical NIR \feii{} bump \citep{Garcia-Rissmann2012}, and its major reddening, using the I~Zw~1 template might introduce potential biases into subsequent analysis.

\citet[][; hereafter \citetalias{Park2022}]{Park2022} created a new template based on the narrow-line Seyfert 1 galaxy Mrk 493, covering the rest-frame wavelengths of 4000–5600\,\AA{}. Compared to I~Zw~1, Mrk 493 showcases narrower broad-line widths, lower reddening, and a less extreme Eddington ratio. The most significant differences between the \citetalias{BorosonGreen92} and \citetalias{Park2022} templates can be seen in the region of the \hb{} line. Since the Mrk 493 template covers only the rest-frame wavelength of 4000–5600\,\AA{}, we supplement the missing wavelength coverage with the I~Zw~1 template. Throughout this paper, when referring to using the \citetalias{Park2022} \feii{} template, we refer to the Mrk 493 template supplemented with I~Zw~1 template coverage at $\lambda>5600$\,\AA{}. 


To ensure a proper fit to the quasar continuum and iron blend, we perform the fitting procedure in two stages. In stage one, we fit the quasar continuum and \feii{} pseudo-continuum of each spectrum separately. The continuum model is fitted in rest-frame wavelength windows least contaminated by \feii{} or other emission lines: 3990-4010\,\AA{}, 4140-4160\,\AA{}, 4200-4230\,\AA{}, 5450-5480\,\AA{}, 5580-5630\,\AA{}, 5730-5770\,\AA{}, and 6900-7375\,\AA{}, excluding the detector gap. These regions were selected to provide adequate coverage of the continuum at both the short and long wavelength ends. Due to the significant presence of I~Zw~1 template in previous studies, we perform the spectral (and subsequent statistical) analysis with both \feii{} templates. The \feii{} templates are fitted in the rest-frame wavelength windows of 4435-4700\,\AA{}, and 5100-5550\,\AA{}. To model the varying broadening of the iron emission across our sample, we convolve each template with a Gaussian kernel, whose width is included as a free parameter constrained to the range of $900 - 10\,000$\,km\,s$^{-1}$, set to reflect the velocity distribution of the BLR gas \citep[e.g.,][]{Kovacevic2026}. 
In this stage of the fitting routine, we also determine the best model of the underlying quasar continuum (single or broken power-law) using the Bayesian information criterion \citep[BIC;][]{Schwarz1978}. The better fit is marked with a lower BIC value. We choose the more complex model if the $\Delta_\mathrm{BIC}>10$ \citep{Kass1995}. The resulting parameters are then used as initial values in the second stage of our fitting routine, where the continuum and \feii{} pseudo-continuum are fitted simultaneously in rest-frame regions of 3990-4010\,\AA{}, 4140-4160\,\AA{}, 4435-4770\,\AA{}, 5080-5770\,\AA{}, 5980-6250\,\AA{}, and 6800-7550\,\AA{}. 


\subsection{Emission lines}\label{sec:emission lines}

\begin{figure*}[t]
    \includegraphics[width=\textwidth]{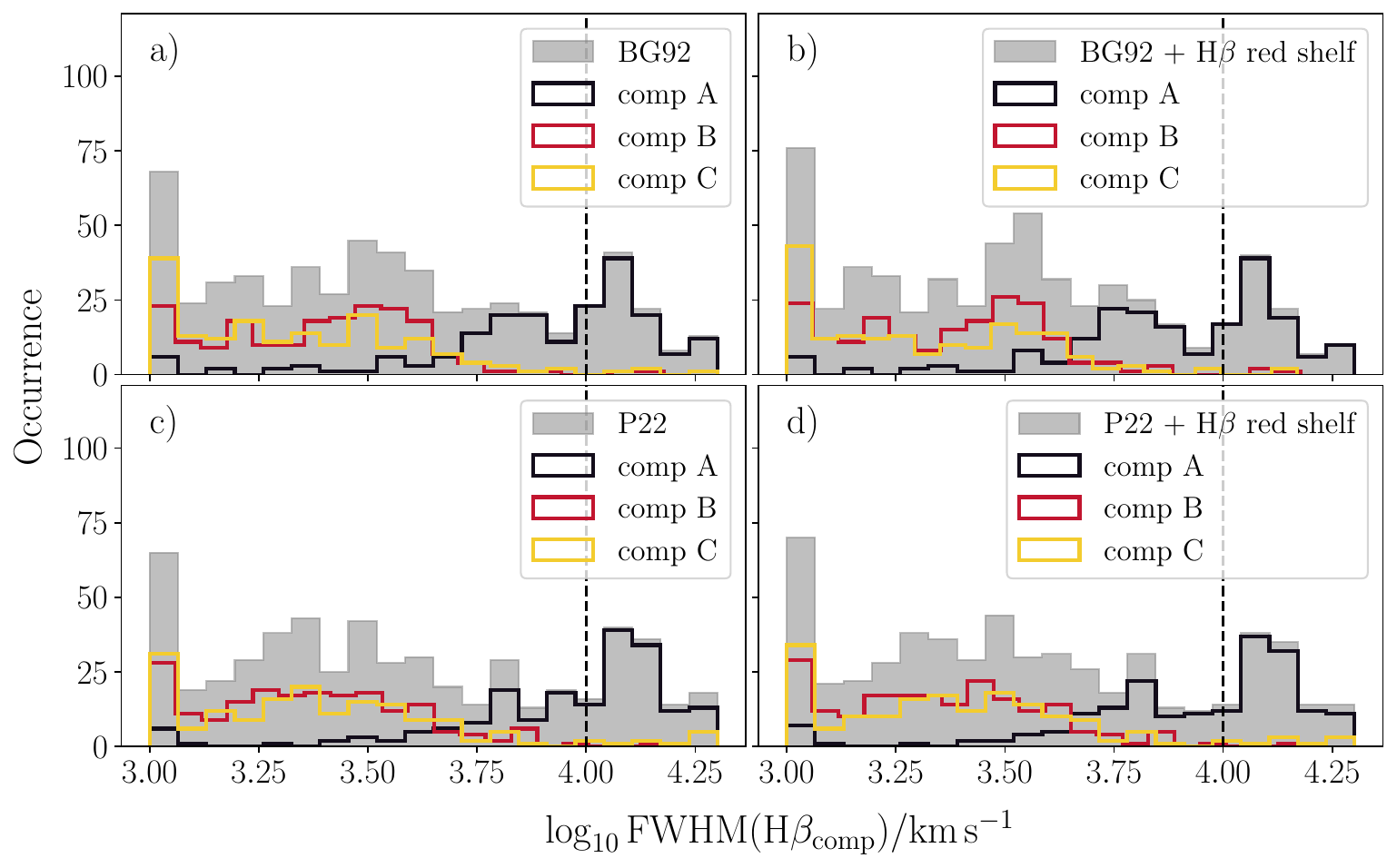}
    \centering
    \caption{The FWHM distribution of broad components in the \hb{} emission lines for different fit setups. In the first row, we show the FWHM distribution considering the \citetalias{BorosonGreen92} Fe\,{\tiny II} template, with the \hb{} red shelf (\textit{a}) excluded and (\textit{b}) included. In the second row, we show the same parameters when using the \citetalias{Park2022} template, without (\textit{c}) and with (\textit{d}) \hb{} red shelf. The full distribution of all components is shown with gray shaded region, while the FWHM distribution of each component is shown with purple, red, and yellow for components A, B, and C. The vertical dashed line at FWHM(\hb{}$_\mathrm{comp}$) = 10\,000\,km\,s$^{-1}$ represents the distinction between the ``broad'' component (BC) and ``very broad'' component (VBC) as seen in e.g., \cite{Coffey2019}.}
    \label{fig:hb fwhm}
\end{figure*}

After subtracting the best-fit continuum and \feii{} pseudo-continuum, we fit the emission lines which might be present in the quasar spectra. Due to the redshift range of our sample, we see a variety of spectral lines from \oii{}$\lambda\lambda3727,\,3728$ to \hei{}$\lambda7067$. Due to the redshift distribution, all quasars in our sample can showcase the following emission lines: \hg{}, \oiiiau{}, \hb{}, \oiii{}$\lambda\lambda4960,\,5008$, \hei{}$\lambda5877$, \oi{}$\lambda6302$, \ha{}, \nii{}$\lambda\lambda6550,\,6585$, and \sii{}$\lambda\lambda6718,\,6731$. Throughout this work, we use the vacuum line wavelengths presented in \cite{NIST_ASD}. We note that the large number of components used to fit the emission line shapes of the spectra can be degenerate with each other (e.g., the broad components in Balmer lines).

We start by fitting the narrow components of \hb{}, \oiii{} doublet, \ha{}, and \nii{} doublet. These narrow lines are fitted simultaneously with a Gaussian model, assuming a single redshift and FWHM determined from a uniform prior of at least double the instrumental resolution \citep[$v\sim250$\,km\,s$^{-1}$;][]{Shajib2025} to prevent the algorithm from fitting noise in low SNR spectra, and a maximum of 1000\,km\,s$^{-1}$ \citep[e.g.,][]{Shen2011,Yang2023}. 
We fix the flux ratio of \oiii{}$\lambda5008$ and \oiii{}$\lambda4960$ (to 2.98), as well as of \nii{}$\lambda6550$ and \nii{}$\lambda6585$ \citep[to 0.33; e.g.,][]{Osterbrock2006}. To ensure that the narrow \hb{} line is fitted, if the fit requires a narrow \ha{} line, we require that \ha{}/\hb{} $> 2.5$, allowing for both Case A and Case B recombination scenarios \citep{Osterbrock2006}.

\begin{figure}[t]
    \includegraphics[width=\linewidth]{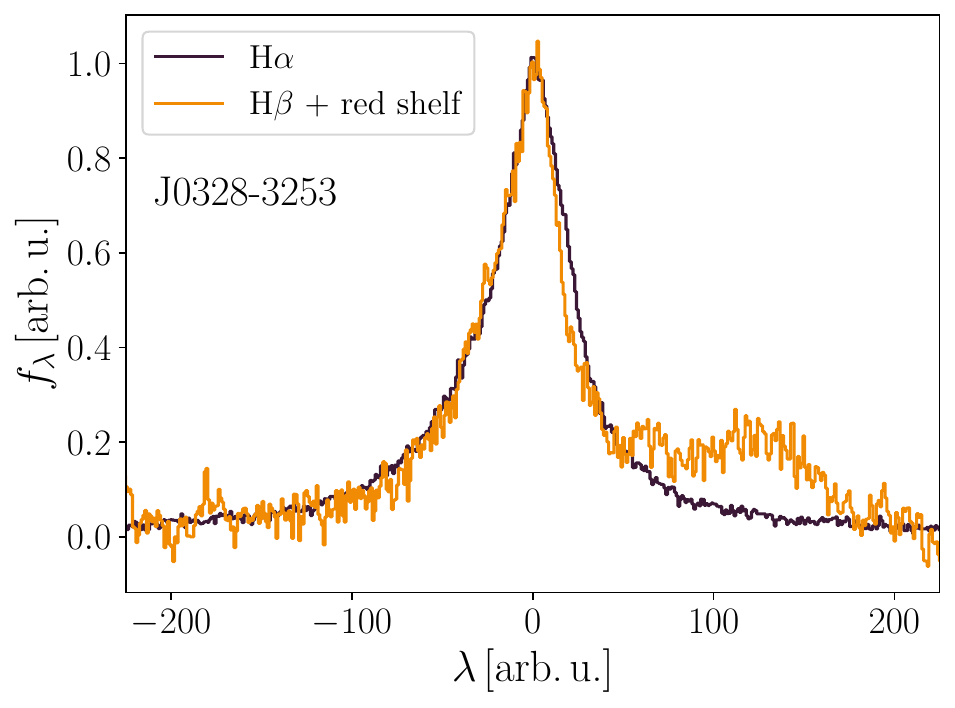}
    \centering
    \caption{The overlay of normalized \ha{} and \hb{} emission lines in the spectrum of J0328-3253, where the continuum, Fe\,{\tiny II} pseudo-continuum and [O\,{\tiny III}] doublet are subtracted. The \hb{} line shows the presence of the so-called ``\hb{} red shelf''. The \hb{} red shelf is observed as an asymmetrical red wing of the \hb{} line, which is not present in \ha{} emission. \cite{Veron2002} attributes this excess emission to the presence of broad \hei{}$\lambda4923$ and \hei{}$\lambda5017$ lines.}
    \label{fig:hbshelf}
\end{figure}

In addition to the narrow components, we model the broad \hb{} and \ha{} emission lines, which arise from the BLR. To prevent overfitting of the broad wings, we completed two sets of fits with two and three Gaussian components. These components are allowed a FWHM of 1000\,km\,s$^{-1}$ to 20\,000\,km\,s$^{-1}$. This FWHM prior is used for all broad \hb{} and \ha{} components found in our spectra. We do not tie the \ha{} and \hb{} kinematic properties (FWHM and redshift), as both lines do not originate from the same region due to the different optical depths of each line \citep[e.g.,][]{Bentz2010,Grier2017}. The best fit model of the broad \ha{} and \hb{} components for each quasar is determined with the BIC calculated over both the \ha{} and \hb{} regions. Similar to the continuum model, we choose the more complex model if $\Delta_\mathrm{BIC} > 10$. For the \citetalias{BorosonGreen92} \feii{} template, 8\% of quasars are preferably fitted with two Gaussian broad components, while for the \citetalias{Park2022} template we observe a 12\% preference for this model. 

Out of the 206 objects in our quasar sample, 5 (J0905+0300, J1207-0005, J1209-0006, J1215-0148$_\mathrm{B}$, and J1550+4318) show no evidence of broad components in the \ha{} and \hb{} emission lines. These objects are faint ($\log_{10}\Lwav$/erg\,(s\,\AA)$^{-1}\lesssim40.9$) and were included in the sample as candidate obscured quasars. \cite{Matsuoka2026}, who focus on objects detected in the SHELLQs survey \citep{Matsuoka2016}, show that 4 out of the 5 objects (J0905+0300, J1207-0005, J1209-0006, and J1215-0148$_\mathrm{B}$) with no broad lines can be categorized as galaxies which showcase extended morphology. The nature of J1550+4318, which \cite{Matsuoka2026} did not classify as a galaxy, might be attributed to obscured AGN activity, and further deeper observations are required to confirm this hypothesis. We present the spectra of these objects in Figure \ref{fig:notbroad}. 
J0911+0152 also showcases no broad components in our data, however, we note that this spectrum has a very low continuum signal-to-noise ratio (SNR $\approx1.5$). \cite{Onoue2026} present a SNR = 25 JWST/NIRSpec spectrum of this quasar, which shows a definite broad component of FWHM(\hb{}) = 3770 $\pm$ 583\,km\,s$^{-1}$. Due to the low SNR spectrum of J0911+0152 in our sample, we exclude it from subsequent analysis.  

\begin{figure*}[t]
    \includegraphics[width=\textwidth]{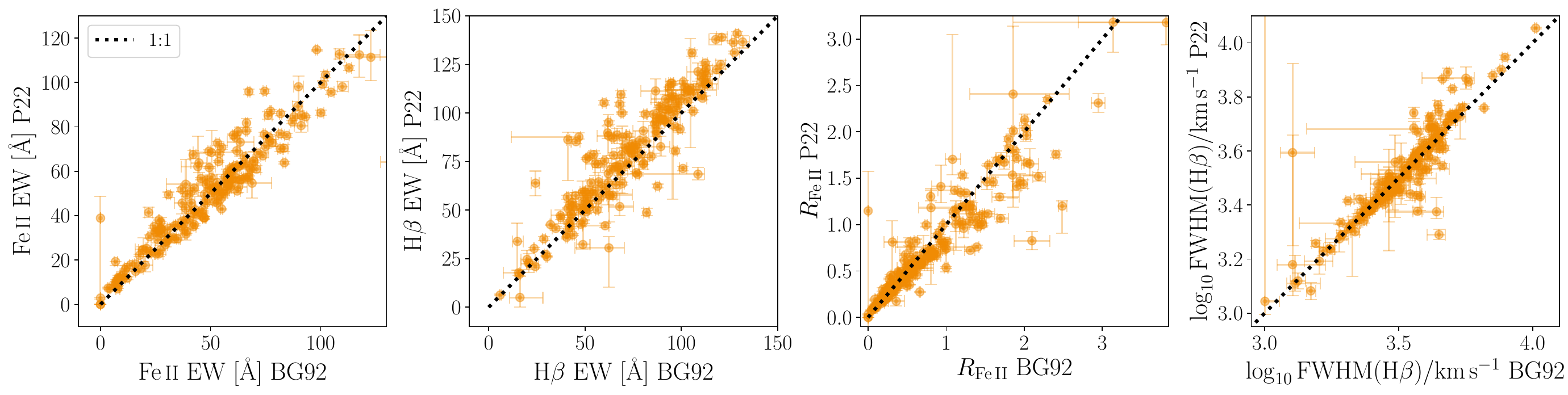}
    \centering
    \caption{The comparison between the measured line properties depending on the Fe\,{\tiny II} template used. We compare the measured Fe\,{\tiny II} EW, \hb{} EW, $R_\mathrm{\feii}$, and FWHM(\hb{}). The measured properties with the \citetalias{BorosonGreen92} template are always on the $x$ axis, while the \citetalias{Park2022} template is on the $y$ axis. The dotted black line marks the 1:1 ratio of the two measurements.}
    \label{fig:iron difference}
\end{figure*}

To accurately capture the possible presence of gas outflows from the narrow line regions (NLRs), 
we add a single Gaussian component to both the \oiii{}$\lambda4960$ and \oiii{}$\lambda5008$. 
We require these two Gaussians to have the same width and offset with respect to the systemic redshift. Since \cite{Liu2026} found extreme \oiii{} outflows with FWHMs up to $\sim8400$\,km\,s$^{-1}$ in luminous ($\log_{10}\Lbol/$erg\,s$^{-1}$ > 47) high-redshift quasars, we apply a uniform FWHM prior from $1000$\,km\,s$^{-1}$ to $9000$\,km\,s$^{-1}$ to allow for similar extreme cases. As for the narrow components, we fix the flux ratio of the two \oiii{} Gaussians to their theoretical value of 2.98. We do not fit for the outflow component in the \nii{} doublet, assuming its presence to be negligible when compared to the broad components of the \ha{} line. 

Lastly, we model any additional emission lines found in the spectra of our sample. For \hg{} and \hd{} (57.7\% of our quasars have a redshift allowing for \hd{} observation), we use two Gaussians to capture both narrow (FWHM prior of $250 - 1000\,\mathrm{km\,s^{-1}}$) and broad (FWHM prior of $1000-10\,000\,\mathrm{km\,s^{-1}}$) components of the higher order Balmer lines. We do not use more than two Gaussians to model their broad components, as their SNR is significantly weaker than that of \hb{} or \ha{}. All additional lines are modeled with a single Gaussian, with no distinction between the core and broader segments of the line. In this case, we set a prior of the FWHM in the ranges of $250 - 5000$\,km\,s$^{-1}$. For quasars at $z\leq6.4$ (84.1\% of the \textit{Aether} sample), we include a \hei{}$\lambda7067$ emission line model. For quasars which lie at $z\geq6.4$ (16.5\% of the \textit{Aether} quasars), we include an additional set of lines: the \neiii{}$\lambda\lambda3869,\,3969$ doublet with a fixed flux ratio of 3.33 \citep{Ji2023Neiii}, \hei{}$\lambda3890$, and \he{}. Our highest redshift sample of quasars at $z \geq 6.7$ (5.8\% of our sample) also showcases the \oii{}$\lambda\lambda3723,\,3726$ doublet, which we model with a flux ratio ranging from 0.35 to 1.45 \citep{Sanders2016}.

\subsection{Distribution of the broad \hb{} width} \label{sec:broad}

Precise modeling of the broad emission line profiles in quasars enables proper understanding of AGN as they are direct indicators of the structure and kinematics of the gas in their central regions. The FWHM distribution of each fitted \hb{} broad component is shown in Figure \ref{fig:hb fwhm}. Compared to low-$z$ surveys ($z\lesssim1$), such as \cite{Coffey2019}, we recover a hint of bimodality in the FWHM distribution of fitted broad components -- a ``broad'' (BC; FWHM$_\mathrm{BC}\lesssim10\,000$\,km\,s$^{-1}$) and a "very broad" component (VBC; FWHM$_\mathrm{VBC}\gtrsim10\,000$\,km\,s$^{-1}$; dotted line in Fig. \ref{fig:hb fwhm}). This bimodality is prominent when using the \citetalias{Park2022} iron template, while it is less pronounced in the \citetalias{BorosonGreen92} fits. The presence of a VBC is observed primarily in Population B quasars \citep[e.g.,][]{Sulentic2017} and is predominately redshifted compared to systemic velocity \citep{Deconto2023, Wolf2020}. Though the nature of the VBC is not yet fully understood, it is believed to be emitted by a highly ionized gas situated in the innermost region of the BLR \citep{Popovic2004, Marziani2010, Hu2020}. The distinction between the BC and VBC emitting regions hints at a possible stratification of the gas. BLR stratification was reported as a possible explanation behind the variability in the profiles of \heii{}$\lambda4686$ and \hb{} in NGC 5548 in reverberation studies \citep{Peterson1986}. The presence of both BC and VBC components in the spectra of quasars at $z\gtrsim7$ was also found by \cite{Bosman2024,Bosman2025} in 2/3 of their sample. Others propose that the VBC can be attributed to the outer regions of the accretion disk itself \citep[e.g.,][]{Bon2009} with little to no connection to the BLR.

Another explanation for the VBC in \hb{} is the presence of broad \hei{}$\lambda4923$ and \hei{}$\lambda5017$ lines originating closer to the central ionizing source \citep{Veron2002}. These broad \hei{} lines can be observed as an asymmetrical redshifted broad wing in \hb{}, named the ``\hb{} red shelf'', that is not present in the \ha{} line. To account for possible presence of the \hb{} red shelf in our quasar sample, we follow the procedure described in \cite{Veron2002}. First we subtract the best-fit continuum and \feii{} model and overlay the flux-normalized \ha{} and \hb{} emission lines (see Fig. \ref{fig:hbshelf}). We 
visually inspect for excess emission in the red wing of \hb{}. We find that a \hb{} red shelf emission might be present in 37\% of our sample. For these quasars, we introduce 
two additional Gaussian models to represent the \hei{}$\lambda4923$ and \hei{}$\lambda5017$ lines. These two \hei{} lines have the same priors as the broad components of the higher order Balmer lines described in Section \ref{sec:emission lines}. To compare the two models (original double/triple Gaussian model and the \hb{} red shelf model), we calculate their BICs. We find that including the \hb{} red shelf improves $\sim25\%$ of all quasar fits when using \citetalias{BorosonGreen92} template and $\sim14\%$ when using \citetalias{Park2022} template. 
The resulting FWHM(\hb{}) distribution and its comparison to the FWHM(\hb{}) distribution without using the \hb{} red shelf is shown in Figure \ref{fig:hb fwhm}.
\begin{figure}[t]
    \includegraphics[width=\linewidth]{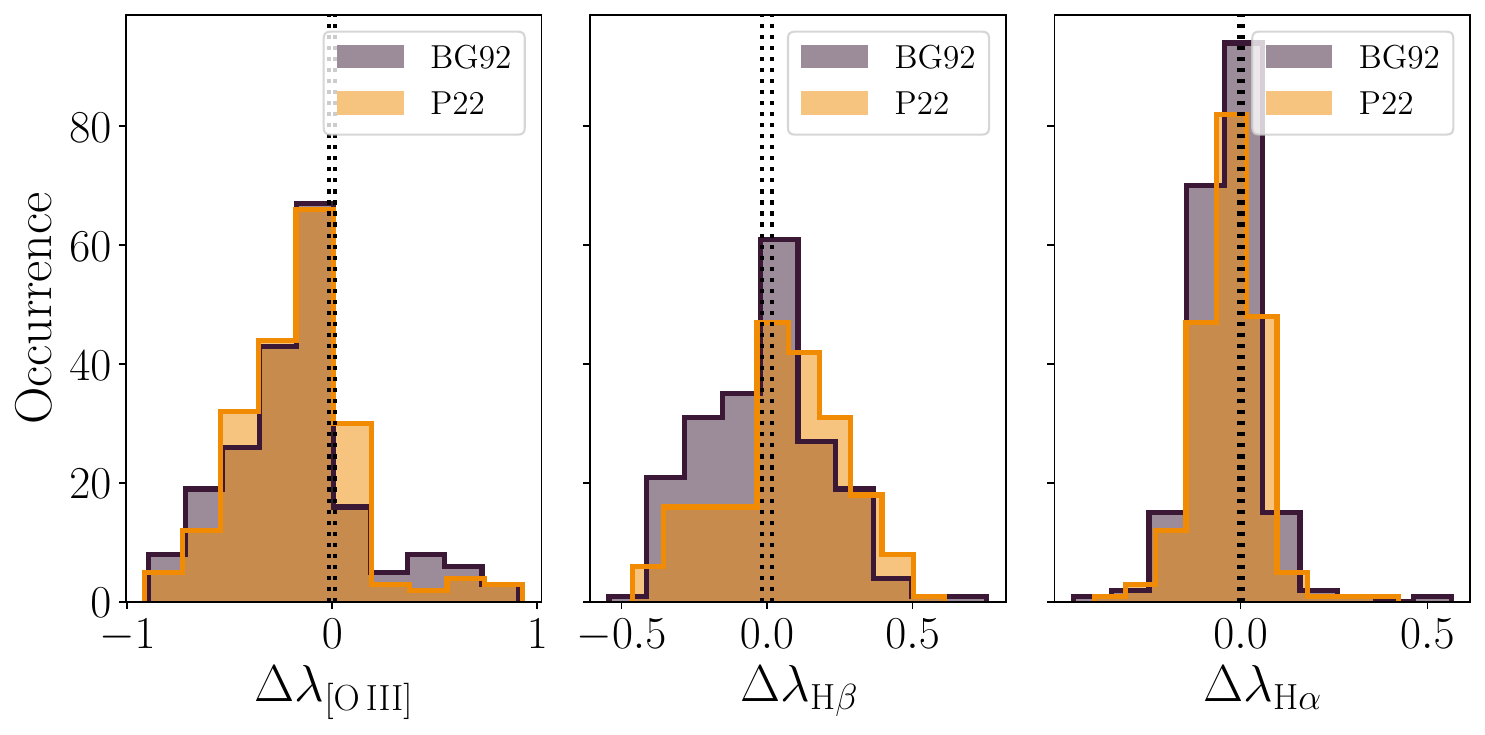}
    \centering
    \caption{The distribution of the asymmetry index $\Delta\lambda$ for [O\,{\tiny III}], \hb{}, and \ha{}, derived for a base fractional intensity of 15\%. The indices measured with \citetalias{BorosonGreen92} template are displayed with purple histogram, while the indices for \citetalias{Park2022} template are shown in yellow. The dotted lines in each panel show the corresponding median upper and lower $1\sigma$ uncertainty.}
    \label{fig:asymmetry}
\end{figure}

Lastly, we address the broadest components that converge close to the high end of our FWHM prior ($\gtrsim19\,000$\,km\,s$^{-1}$) and showcase low amplitudes (10\% of the peak flux density). Present in 7\% of our quasar sample when using \citetalias{BorosonGreen92} (10\% for the \citetalias{Park2022} \feii{} template), these components are shown in spectra where the full broad line displays FWHM $\lesssim5000$\,km\,s$^{-1}$. Studies at low-$z$ show that the line profile changes from Lorentzian in Population A to multi-Gaussian in Population B, i.e., the profile shape changes at $\sim4000$\,km\,s$^{-1}$ \citep[e.g.,][]{Marziani2003,Cracco2016,Loiacono2024}. Since the wings of the Lorentzian profile follow a quadratic polynomial, instead of an exponential function seen in the wings of a Gaussian profile, these broad low-amplitude components very likely compensate for the difference between these two line profiles. Changing the functional form of the line model from multi-Gaussian to Lorentzian, however, does not change the results presented in this work.



\subsection{\feii{} template effect on the measured line properties}\label{sec:fe temp}
As mentioned above, the two \feii{} templates used in this work differ in the region around \hb{}. For an in-depth comparison between the two templates, we point the reader to \citetalias{Park2022}, Section 5. Both \feii{} and \hb{} properties are highly affected by the presence of non-iron lines present in the \hb{} region of the \citetalias{BorosonGreen92} template. These non-iron lines produce higher integrated \feii{} fluxes as well as an elevated EW(\feii{}) measured within the region 4434–4684\,\AA{}. On the other hand, the integrated flux of \hb{} and EW(\hb{}) display significantly lower values than those measured for \citetalias{Park2022} template. Additionally, the FWHM(\hb{}) is also affected in some cases. 
In Figure \ref{fig:iron difference} we compare the measured properties of our sample when using each \feii{} template. 

Similar effects on the observed properties based on the chosen iron template were observed in the rest-frame UV by \cite{Schindler2020}. In this study, the derived $\mbh$ differ by $\sim0.1$\,dex, while the $\Eratio$ differs by $\sim1\,$dex. Though the overall effect on the properties of the quasar population in our study is not as drastic as the one observed by \cite{Schindler2020}, we highlight that the choice of iron template affects the extreme end of the quasar population. In these cases, we see an increase up to $\sim30\%$ in the measured $R_\mathrm{\feii{}}$ \citep{Gloudemans2026} and a $\sim40\%$ increase in the measured \hb{} FWHM when using the \citetalias{BorosonGreen92} \feii{} template. This translates to $\sim0.5\,$dex difference in the calculated $\mbh$. 

Due to the historical use of the \citetalias{BorosonGreen92} template present in the low-$z$ comparison samples (described in Section \ref{sec:ms}), we focus our analysis on this template and only summarize the results with the \citetalias{Park2022} template.


\subsection{Emission line asymmetries}
Some emission lines in the spectra of AGN can show asymmetries in their line profiles, due to the structure and kinematics of the line emitting gas. Asymmetry is defined as the centroid wavelength shift of a broad element compared to the centroid wavelength of the peak component \citep{Heckman1981}. The asymmetry parameter or broad Balmer lines is a useful tool to assess the structure of the BLR and the underlying kinematics of each layer in the stratified BLR gas \citep[e.g.,][]{Zamfir2010}. When used to determine the structure of the BLR, the asymmetry parameter includes only the broad line components, where the VBC serves as the base line element. Additionally, it reveals the strength of outflows in the NLR region with e.g., the \oiii{} doublet, in which case, both the narrow and broad components of the line are used \citep[e.g.,][]{Heckman1981,Zakamska2016, Wolf2020}. Including the asymmetry index of the emission lines in our statistical analysis allows us to study the impact of the gas kinematics and structure on the diversity of type 1 AGN. To determine the asymmetry parameter of \hb{}, \ha{}, and \oiii{}, we follow the definition introduced by \cite{Heckman1981}:
\begin{equation}
    \Delta\lambda = \frac{\alpha_\mathrm{r} - \alpha_\mathrm{b}}{\alpha_\mathrm{b} + \alpha_\mathrm{r}}\,,
\end{equation}
where $\alpha$ is the wavelength distance between the centroid peak wavelength and the blue/red edge of the line defined by 15\% peak intensity. Blueward (redward) asymmetry, where the line shows excess emission in the blue (red) wing of the line, is defined by a negative (positive) asymmetry index. In the case of the Balmer lines, we reconstruct the broad line component using the best fit determined above. The resulting asymmetry distribution of each line can be found in Figure \ref{fig:asymmetry}. 

\subsection{Bolometric luminosity, black hole mass, and Eddington ratio}\label{sec:mbh}
In addition to the spectral properties of our high-$z$ quasar sample, we want to extend the analysis of the quasar main sequence to the physical properties of the BH. We measure the continuum monochromatic luminosity at rest-frame $\lambda = 5100$\,\AA{}. The bolometric luminosity of our sample is measured following the bolometric correction to the monochromatic luminosity $\Lwav{}$ shown in \cite{Richards2006}, and updated by \cite{Shen2019}:
\begin{equation}
    \Lbol = 9.26\,\lambda\,\Lwav\,,
\end{equation}
where $\lambda = 5100$\,\AA{}, as this correction is commonly used in other high-$z$ studies \citep[e.g.,][]{Yang2023, Loiacono2024, Wolf2026}. We note, however, that this correction is known to overestimate the bolometric luminosity of luminous quasars \citep[e.g.,][]{Runnoe2012,Saccheo2023}. The measured bolometric luminosities are reported in Table \ref{tab:catalog_columns}.

\begin{figure}[t]
    \includegraphics[width=\linewidth]{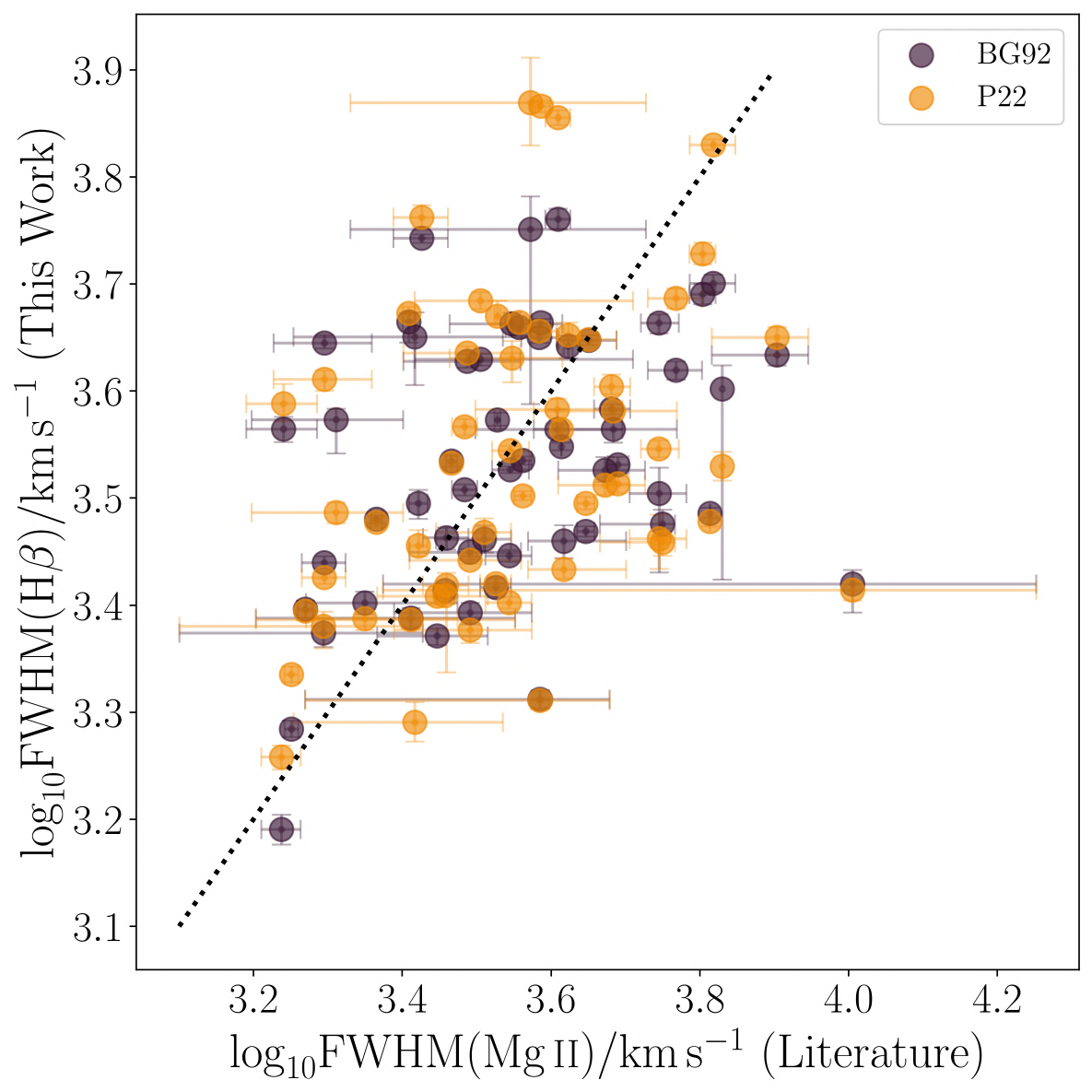}
    \centering
    \caption{The comparison between the FWHM of the Mg\,{\tiny II} line from the literature \citep{Willott2010BH,Mazzucchelli2017,Onoue2019,Reed2019,Shen2019,Andika2020, Farina2022} and the FWHM(\hb) measured in this work. The FWHMs measured for \citetalias{BorosonGreen92} Fe\,{\tiny II} template are depicted with purple, while the \citetalias{Park2022} template estimates are shown in yellow. The dotted black line marks the locus of FWHM(Mg\,{\tiny II}) = FWHM(\hb{}).}
    \label{fig:mgii mass}
\end{figure}

We calculate BH masses using single-epoch virial mass estimates. Assuming that the clouds in the BLR are orbiting the central BH in virial motion, the velocity of the gas traces the gravitation potential of the central BH mass $\mbh$ following the virial theorem:
\begin{equation}
    \mbh = \frac{R_\mathrm{BLR}v_\mathrm{BLR}^2}{G}\,,
\end{equation}
where $R_\mathrm{BLR}$ is the radius of the BLR and $v_\mathrm{BLR}$ is its velocity. The FWHM of the broad lines traces the line-of-sight velocity of the gas. Correcting the FWHM for projection effects due to the geometric form factor $f$ in order of unity, we can obtain the Keplerian velocity of the gas as $v_\mathrm{BLR}^2 = f\cdot\mathrm{FWHM_{BLR}^2}$. The radius of the BLR can be obtained via reverberation mapping (RM) which has shown a tight correlation between the luminosity of the quasar and the $r_\mathrm{BLR}$ \citep[e.g.,][]{Kaspi2000,Kaspi2005,Bentz2013}. Despite potential biases, RM introduces single-epoch scaling relations dependent only on the FWHM of the broad lines and the continuum or line luminosity:
\begin{equation}
    \log_{10}\left(\frac{\mbh}{\msun}\right) = a + \log_{10}\left[\left(\frac{\lambda L_{\lambda}}{10^{44}\,\mathrm{erg\,s^{-1}}}\right)^b\left(\frac{\mathrm{FWHM}}{1000\,\kms}\right)^c\right]\,.
\end{equation}

To measure the FWHM of the broad Balmer component, we first reconstruct the best-fit emission line model without the narrow component. When a broad component converges on the lower FWHM prior boundary (FWHM = 1000\,km\,s$^{-1}$), we remove this component from the reconstructed broad emission line model if its best-fit 1$\sigma$ redshift posterior overlaps with the best-fit 1$\sigma$ redshift posterior of the narrow component. This ensures we remove any narrow ``contamination'' to the broad component. The FWHM is then measured on the final best-fit reconstructed broad emission line, i.e., the sum of all confirmed broad components.

Given their extensive use in the low-$z$ surveys from both RM studies and single-mass epoch relation comparisons, \hb{} is typically considered as the most reliable tracer of BH mass \citep[e.g.,][]{Kaspi2000,Shen2012,Derosa2018}. We consider the single-epoch BH mass estimators introduced in \cite{Greene2005,Vestergaard2006,DallaBonta2025} using the FWHM and luminosity of the broad \hb{} (or \ha{}) paired with $\Lwav$ or line luminosity. Each relation has an intrinsic scatter of $\sim0.3-0.5\,$dex \citep{Greene2005}, $0.43\,$dex \citep{Vestergaard2006}, and $0.2-0.3\,$dex \citep{DallaBonta2025}. Though there are some variations between these estimators, they largely follow a 1:1 ratio within the intrinsic scatter of the relations ($\sim0.4\,\mathrm{dex}$). The BH masses can be found in Table \ref{tab:catalog_columns} where we only report the uncertainties associated with the line fitting process without the associated intrinsic scatter of the relations. We use Eq.\ 5 in \cite{Vestergaard2006} to calculate the fiducial mass of our quasar sample. Detailed description and comparison of the \textit{Aether} sample $\mbh$ between different estimators at high-$z$ will be included in Farina et al., in prep. We give a brief description here. The median $\mbh$ of the \textit{Aether} sample is $\log_{10}\mbh/M_\odot = 8.92$ with the 16th percentile of $\log_{10}\mbh\,_{,16}/M_\odot = 8.50$ and 84th percentile of $\log_{10}\mbh\,_{,84}/M_\odot = 9.33$.

\begin{figure}[t]
    \includegraphics[width=\linewidth]{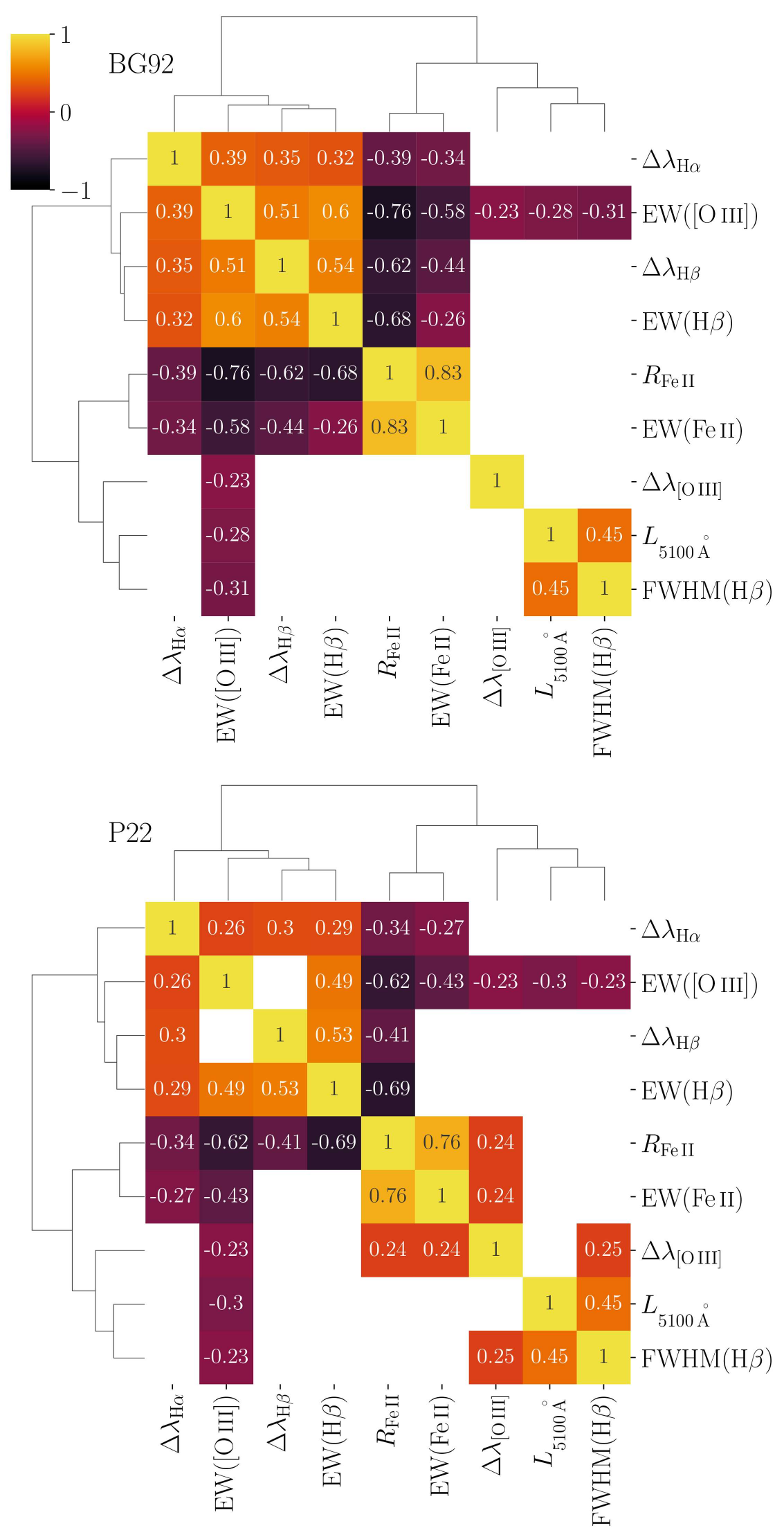}
    \centering
    \caption{Hierarchically clustered Spearman correlation matrices for \citetalias{BorosonGreen92}  Fe\,{\tiny II} template (\textit{top}), and \citetalias{Park2022} template (\textit{bottom}). A dendrogram shows the hierarchical relationship between the selected spectral properties of the quasar sample. All correlations which were statistically insignificant ($p > 0.05/36$) have been masked.}
    \label{fig:corr matrix}
\end{figure}

\begin{figure}[t]
    \includegraphics[width=\linewidth]{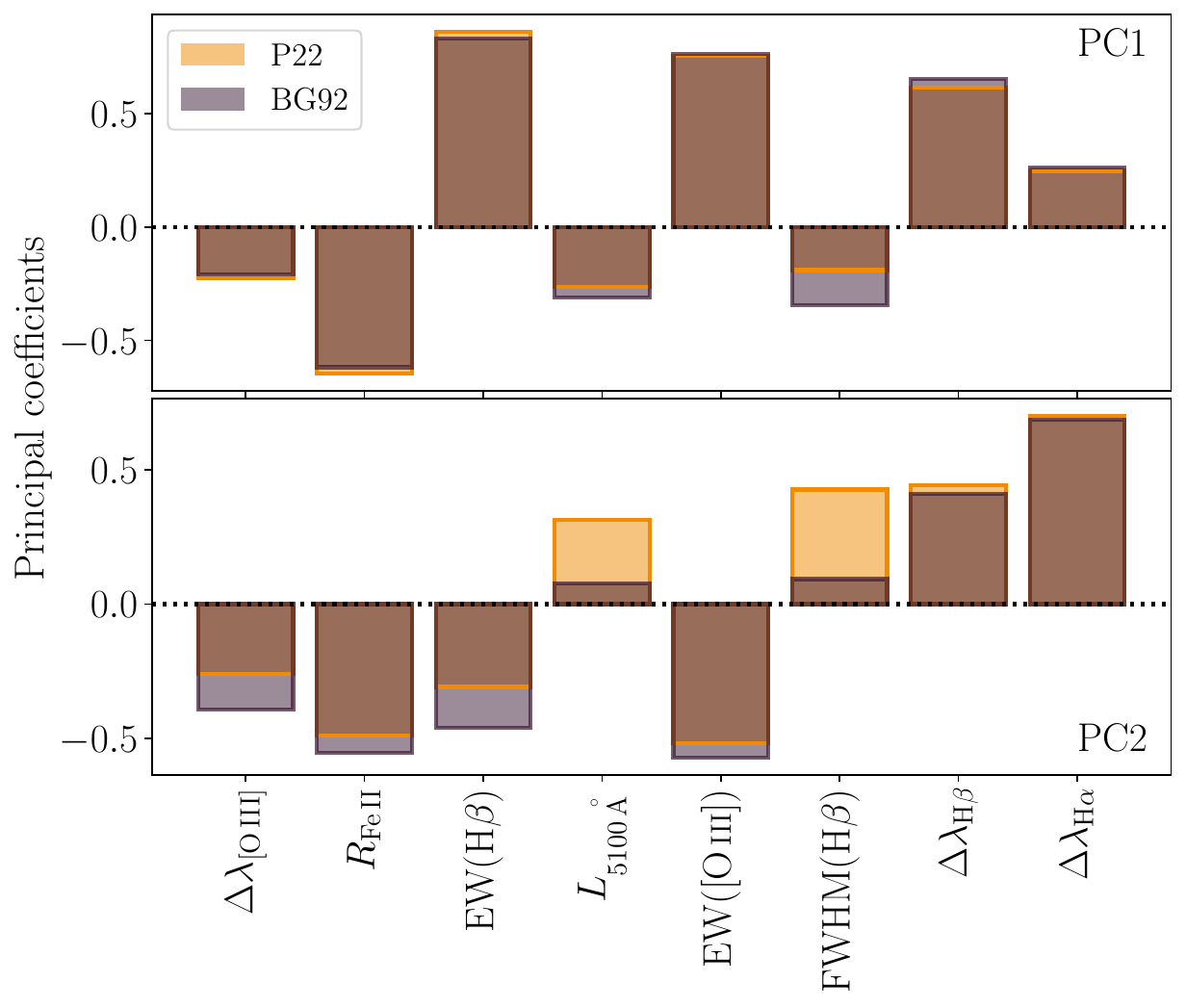}
    \centering
    \caption{The factor loadings which drive the first and second principal component. We show PC1 in the top panel and PC2 in the bottom panel. The factor loadings calculated for \citetalias{Park2022} Fe\,{\tiny II} template are shown in yellow, while for \citetalias{BorosonGreen92} template they are shown in purple.}
    \label{fig:pca}
\end{figure}

\begin{figure*}[t]
    \includegraphics[width=\linewidth]{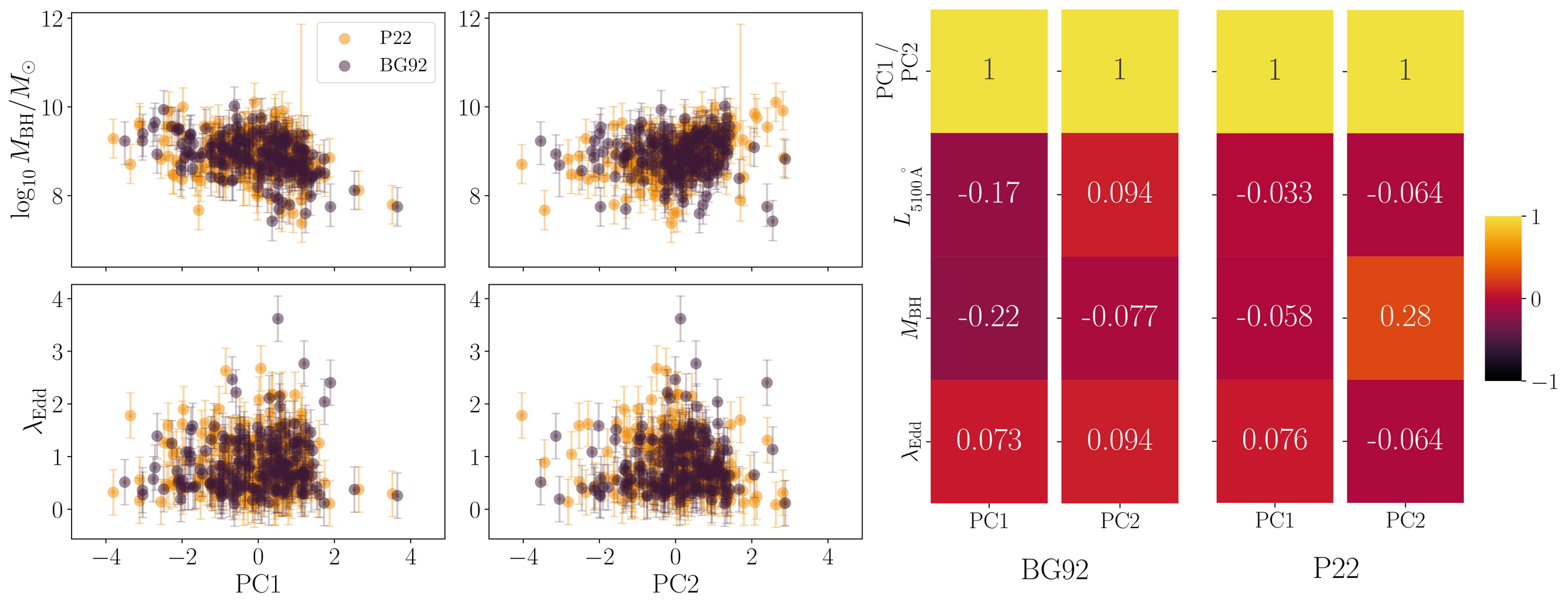}
    \centering
    \caption{(\textit{Left}) Correlation of $\mbh$ and $\Eratio$ with each principal component for each quasar. Correlations with the \citetalias{Park2022} Fe\,{\tiny II} template are shown in yellow, while for \citetalias{BorosonGreen92} template they are shown in purple. (\textit{Right}) The Spearman correlation matrices for each principal component and physical properties of the BLR and central SMBH for each Fe\,{\tiny II} template.}
    \label{fig:pca2}
\end{figure*}

For 57 of our quasars, BH masses were also measured using the broad \mgii{} line \citep{Willott2010BH,Mazzucchelli2017,Onoue2019,Reed2019,Shen2019, Andika2020, Farina2022}. As shown in \cite{Shen2013}, the FWHM of both \hb{} and \mgii{} at low $z$ shows a distinct 1:1 correlation. For the high-$z$ sample, we show the correlation between the FWHM of \mgii{} and \hb{} in Figure \ref{fig:mgii mass}. 

We measure $\Eratio$ of our quasar sample using the BH masses determined above. $\Eratio$ describes the ratio between the bolometric luminosity $\Lbol$ and Eddington luminosity $\Ledd$, which is the theoretical maximum luminosity emitted by an object in hydrostatic equilibrium, assuming spherical geometry \citep{Eddington1926}. We report $\Eratio$ for each BH mass estimator in Table \ref{tab:catalog_columns}. The detailed report of the accretion rates will be given in Farina et al., in prep., though we provide a brief description here. The median Eddington ratio is $\Eratio = 0.71$, with the 16th percentile of $\Eratio\,_{,16} = 0.38$ and 84th percentile of $\Eratio\,_{,84} = 1.32$.

\section{Statistical analysis}\label{sec:statistics}

Multiple statistical studies have connected the correlations of the optical 4DE1 plane to the accretion properties of broad-line AGN at $z\lesssim0.8$ \citep[e.g.,][]{BorosonGreen92,Marziani2009,Zamfir2010,Shen2014, Wolf2020}. The 4DE1 formalism has also been proven up to $z < 3.7$ and higher luminosities \citep[$47.4\leq \Lbol \leq 48.4$; ][]{Sulentic2004,Marziani2009, Deconto2023}, though they observe a systematic increase in \hb{} line widths due to higher luminosity in their sample. The strengths of the correlations in the main sequence are, however, yet to be studied at $z \gtrsim 5.6$ due to the small sample size of spectroscopic rest-frame optical observations of high-$z$ quasars \citep{Yang2023,Loiacono2024,Wolf2026, Liu2026}. For this reason, in this Section we perform a full set of statistical tests to evaluate the optical main quasar sequence at high redshift.

\subsection{Correlations of quasar properties at high redshift}
We create a Spearman rank correlation matrix for the measured emission line and continuum properties of our quasar sample, shown in Figure \ref{fig:corr matrix}. As defined by \cite{Schober2018}, correlations of $|\rho|\leq0.1$ are negligible, $0.1<|\rho|\leq0.39$ are weak, $0.39<|\rho|\leq0.69$ are moderate, $0.69<|\rho|\leq0.89$ are strong, while $|\rho|>0.89$ are very strong. Since we are using multiple hypothesis testing in our analysis, we impose the Bonferroni correction \citep[$p_\mathrm{max} = 0.05/36$, where 36 corresponds to the number of pair combinations between the studied properties; ][]{Bonferroni1936} to mask statistically insignificant correlations. We apply hierarchical agglomerative (bottom-up) clustering to our correlations using a distance matrix, using correlation as distance, to group the measured properties into nested clusters \citep[e.g.,][]{Bayes2019}. We find multiple significant correlation clusters in our data, also seen in low-$z$ studies. When using \citetalias{BorosonGreen92} \feii{} template, the significant correlations are:
\begin{itemize}
    \item A strong anti-correlation of $\rho = -0.76$ between $R_\mathrm{\feii{}}$ and EW(\oiii{}$\lambda5008$). This relation is well documented in past studies of the quasar main sequence \citep[e.g.,][]{BorosonGreen92,Wolf2020}.
    \item A moderate correlation of $R_\mathrm{\feii{}}$ with the asymmetry indices of both \hb{} ($\rho = 0.62$) and \ha{} ($\rho = 0.39$). A similar correlation is described in \cite{Wolf2020}.
    \item A relatively strong correlation between $\Lwav$ and FWHM(\hb{}) of $\rho = 0.45$. This correlation is less significant in the low-$z$ sample \citep{Wolf2020}. 
    \item A weak anti-correlation between EW(\oiii{}$\lambda5008$) and FWHM(\hb{}) of $\rho = -0.31$. This anti-correlation is contrary to the very low correlation ($\rho = 0.18$) found in the low-$z$ studies of \cite{Wolf2020}.
\end{itemize}
The reported correlations do not differ significantly when using the \citetalias{Park2022} template, apart form the occurrence of a weak anti-correlation between the \oiii{} asymmetry index and FWHM(\hb{}) and $R_\mathrm{\feii{}}$ ($\rho = -0.25$ and $\rho = -0.24$). In addition to these correlations, we also confirm the trend of $\Delta\lambda_\mathrm{\oiii}$ having a weak link to the properties of the BLR, which was observed by \cite{Wolf2020}. Surprisingly, the correlation between $R_\mathrm{\feii{}}$ and FWHM(\hb{}), which has been shown as the main driver behind the EV1 main sequence plane in past low-$z$ studies \citep[e.g.,][]{BorosonGreen92,Sulentic2000b,Sulentic2000a,Marziani2003, Wolf2020} is shown as statistically insignificant in our work. We discuss the implications of this result in Section \ref{sec:popB}.

\subsection{PCA and its relation to physical properties}
Next we run a principal component analysis (PCA) on the dataset of high redshift quasars, using the \texttt{scikit-learn} implementation of PCA in \texttt{python}. PCA is a linear dimensionality reduction technique, where the data are transformed onto a new coordinate system. PCA is commonly used to tackle datasets with a large number of multicollinear variables to reduce the dimensionality of the original dataset, while preserving the most important information. The directions (principal components or eigenvectors) of the new coordinate system capture the largest variance in the data. For a dataset with $n\times m$ dimensions, the first eigenvector (EV1) is found by minimizing the distance of each data point to the $m$-dimensional vector and explains the most variance in the data. The second eigenvector (EV2) is orthogonal to the first, and describes the most variance left after removing the effect of the first eigenvector. This process can be repeated with $i$ number of iterations, until all variance is explained, with each new principal component being orthogonal to the previous one. Each entry point in a dataset has an associated eigenvalue, which measures the magnitude of explained variance by the associated eigenvector. Each tested property is also linked to the principal components with linear coefficients, which measure the scale of variance each property represents in the given principal component \citep[see e.g.,][]{Shlens2014,Gewers2018}.

When using the \citetalias{BorosonGreen92} (\citetalias{Park2022}) iron template, the first and second principal components (PC1 and PC2) explain 28.5\% and 20.0\% (26.7\% and 21.7\%) of the total variance in our data, respectively. In this work, we refer to the principal components as ``principal component 1 and 2 '' instead of ``eigenvector 1 and 2'' to differentiate our results from the well established EV1 and EV2 found in the low-$z$ Universe. The correlation coefficients of both principal components associated with each parameter are presented in Figure \ref{fig:pca}. The PC1 is highly correlated with the EWs of \hb{} and \oiii{}$\lambda5008$, as well as \hb{} asymmetry. PC1 is also highly anti-correlated with $R_\mathrm{\feii{}}$. The strength of the \oiii{} correlation in PC1 was also observed by \cite{Shen2014}, and the large contribution of the $\Delta\lambda_\mathrm{H\beta}$ in PC1 can be seen in \cite{Wolf2020}. As seen with the correlation matrix, FWHM(\hb{}) does not contribute significantly to the diversity found in the high-$z$ quasar sample, which is driven by the strengths of the \hb{}, \oiii{}, and \feii{} lines. PC2 on the other hand is highly correlated with the \ha{} asymmetry index, $R_\mathrm{\feii{}}$ and EW(\oiii{}). We do not recover the strong anti-correlation between EV2 and $\Lwav{}$ which is shown in \cite{Wolf2020}. 

Following the approach of \cite{BorosonGreen92}, we now extend the statistical analysis on the derived properties of quasars, namely $\mbh$ and $\Eratio$. At low redshift, EV1 was linked to the accreting power of the central BH, traced by $\Eratio$, while EV2 was dominated by the so-called Baldwin effect \citep{Baldwin1977,Baldwin1978,Dietrich2002} and luminosity of the sample \citep[e.g.,][]{Sulentic2000b,Marziani2001,Marziani2010}. \cite{Wolf2020} found a strong correlation between EV2 and $\mbh$, which they link to the evolution of the broad-line AGN population in their sample. To test whether these correlations can be recovered in the early Universe as well, we examine the relations between the PC values of each quasar and their physical properties. As shown in the correlation matrices in Figure \ref{fig:pca2}, there is little to no correlation between $\Eratio$ or $\mbh$ and either of the PCs. With increased accretion rate and mass, the PC values remain constant across the entire sample. To confirm this result, we also construct Spearman correlation matrices for both eigenvectors, shown in the right panel of Figure \ref{fig:pca2}. When using the \citetalias{BorosonGreen92} \feii{} template, PC1 shows very weak anti-correlation with $\mbh$ ($\rho = -0.22$) and $\Lwav$ ($\rho = -0.17$), while PC2 shows no significant correlation with either parameter. In \citetalias{Park2022}, a weak correlation between PC2 and $\mbh$ is observed ($\rho = 0.28$). Compared to low-$z$ studies, where both eigenvectors correlate with $\Eratio$ and $\mbh$ to a very significant degree \citep[$|\rho|>0.75$][]{Wolf2020}, our analysis features much weaker connections, and therefore the accretion rate or mass of the central black hole do not drive the diversity of the type 1 AGN population significantly at this time and in our sample.

\section{The main sequence of quasars in the early universe}\label{sec:ms}
The main sequence of quasars was constructed as a simple and coherent picture of broad-line AGN, using the optical plane of the 4DE1 ($R_\mathrm{\feii{}}$ vs FWHM(\hb{})). As shown by our statistical analysis, a correlation of these parameters is not seen in our sample and therefore the classical ``eigenvector 1'' does not hold true for quasars at $z \gtrsim5.6$. For this reason, we must compare the distribution of the high-$z$ sample in the optical 4DE1 plane to the low-$z$ quasar population, and determine whether we can identify a difference between the two samples. 

\begin{figure*}[t]
    \includegraphics[width=\linewidth]{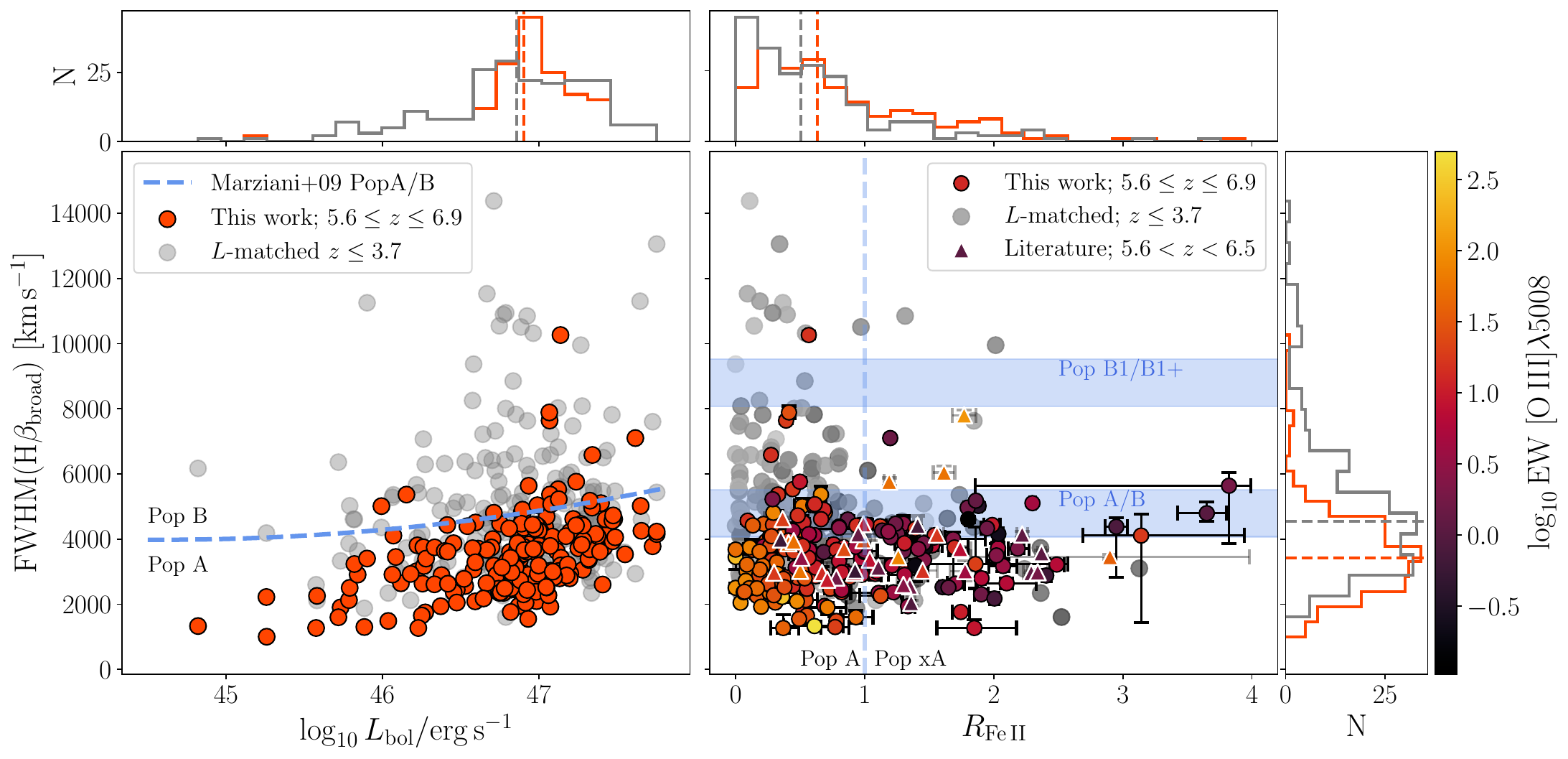}
    \centering
    \caption{(\textit{Left}) The distribution of FWHM(\hb{}) with respect to the bolometric luminosity $\Lbol$ for \textit{Aether} (orange) and luminosity-matched low-$z$ (gray) quasars. The dashed blue line depicts the luminosity-dependent distinction between Population A and B quasars, as postulated by \cite{Marziani2009}. The histogram on top of the panel shows the luminosity distribution of both samples with dashed lines marking their median values. (\textit{Right}) The distribution of the $z\gtrsim5.6$ \textit{Aether} quasars (circles) on the optical 4DE1 plane represented by $R_\mathrm{\feii{}}$ vs FWHM(\hb{}), with the EW([O\,{\tiny III}]$\lambda5008$) acting as the color map. As a comparison sample, we plot the other $z\gtrsim5.6$ quasars with measured optical 4DE1 properties \citep{Yang2023, Loiacono2024,Liu2025, Wolf2026} (triangles), and the low-$z$ luminosity-matched sample (grey circles). The blue shaded regions show the luminosity-dependent Pop A/B and Pop B1/B1+ border \citep{Marziani2009}. The dashed blue line is the delimiter between the Population A and Population xA quasars ($R_\mathrm{Fe\,II} = 1$). Histograms on the top and right of the panel show the distributions of the \textit{Aether} (orange) and low-$z$ (gray) sample. The dashed lines in the histograms mark the median value for each population. }
    \label{fig:ev1MS}
\end{figure*}

To construct the comparison sample, we use quasars with reported EV1 properties at $z\lesssim3.7$. These quasars come from multiple low-$z$ surveys, including the SDSS DR16Q \citep{Wu2022} in the redshift range of $0.1 < z < 0.8$, Hamburg-ESO survey \citep[$1 \lesssim z \lesssim 3.7$;][]{Marziani2009, Deconto2023, Deconto2024}, the ELQS-NIR survey at $3.2\leq z\leq3.7$ (Gharapurkar et al., in prep.), GNIRS-DQS survey \citep[$1.5\lesssim z \lesssim 3.5$;][]{Matthews2021}, and the observed quasar sample from \cite{Shen2016} in $1.5\lesssim z \lesssim 3.5$. For the SDSS sample, we select objects with SNR(broad \hb{}, \feii{}, \oiii{}$\lambda5008$)~>~2. Lastly, we remove the quasars without a broad \hb{} line (FWHM(\hb) > 1000\,km\,s$^{-1}$). To ensure that the low-$z$ sample matches the luminosity distribution of \textit{Aether} ($44.8\leq\log_{10}\Lbol/\mathrm{erg\,s^{-1}}\leq47.8$), we match each of our quasars to a low-$z$ counterpart by finding its nearest ``luminosity'' neighbor, using sampling without replacement. We confirm the validity of the low-$z$ luminosity matched sample by performing a two-sample Kolmogorov–Smirnov (KS) test, which evaluates whether two datasets follow the same distribution. We find $p = 0.07$, confirming the validity of our comparison sample (Fig. \ref{fig:ev1MS}). We also show the previously reported high-$z$ EV1 measurements at $z\geq5.6$ presented in \cite{Yang2023,Loiacono2024,Liu2025,Wolf2026}. The resulting EV1 MS distribution with \citetalias{BorosonGreen92} \feii{} template can be seen in Figure \ref{fig:ev1MS}. 

We now classify our quasar sample into Population A and Population B, following the luminosity-dependent boundary presented in \cite{Marziani2009}. Due to the wide luminosity range of our sample, the Pop A/B boundary scales from FWHM(\hb{}) $\simeq4000\,$km\,s$^{-1}$ at the faint end, to FWHM(\hb{}) $\simeq5500\,$km\,s$^{-1}$ at the bright end (see Figure \ref{fig:ev1MS}). Out of the 200 broad-line quasars in the \textit{Aether} sample, 171 objects are classified as Population A quasars, while 19 are classified as Population B. Next, we categorize the \textit{Aether} quasars into specific subclasses for each population, where the increasing class number corresponds to an increase of $\Delta R_\mathrm{Fe\,II} = 0.5$ and the increasing number of `+' corresponds to an increase of $\Delta\mathrm{FWHM(\hb{})} = 4000\,$km\,s$^{-1}$. The quasars populate the spectral subclasses in the following way: 
\begin{table}[h]
\centering
\setlength{\tabcolsep}{6pt}
    \renewcommand{\arraystretch}{1.1}
    \begin{tabular}{|c|c|c|c|c|c|}
    \hline
     & \textbf{1} & \textbf{2} & \textbf{3} & \textbf{4} & \textbf{1+} \\\hline
    \textbf{Pop A} & 69 & 54 & 28 & 30 & -- \\\hline 
    \textbf{Pop B} & 7 & 7 & 1 & 3 & 1 \\\hline
    \end{tabular}
\end{table}

Compared to the low-$z$ luminosity-matched sample and using the binomial distribution to estimate the population occupation uncertainty, Population B quasars at $z\geq5.6$ comprise only $10\pm2\%$ of the entire sample ($17\pm3\%$ for \citetalias{Park2022} template). In the low-$z$ luminosity-matched sample, population B quasars represent $43\pm4\%$ of the entire population using the same luminosity-dependent Pop A/B distinction. This disparity is shown in the comparison of the FWHM(\hb{}) distribution across the luminosity-matched quasar populations. The median \textit{Aether} FWHM(\hb{})\,$\simeq3425\,$km\,s$^{-1}$, while for the low-$z$ sample, the median FWHM(\hb{})\,$\simeq4545\,$km\,s$^{-1}$. In contrast, the distributions of $R_\mathrm{Fe\,II}$ are indistinguishable across both quasar samples. When using the canonical distinction of FWHM(\hb{})\,$\simeq4000\,$km\,s$^{-1}$, $27\pm3\%$ are classified as Population B, which is a $12\sigma$ difference compared to the low-$z$ sample of $62\pm3\%$ occupancy. 

\begin{figure}[t]
    \includegraphics[width=\linewidth]{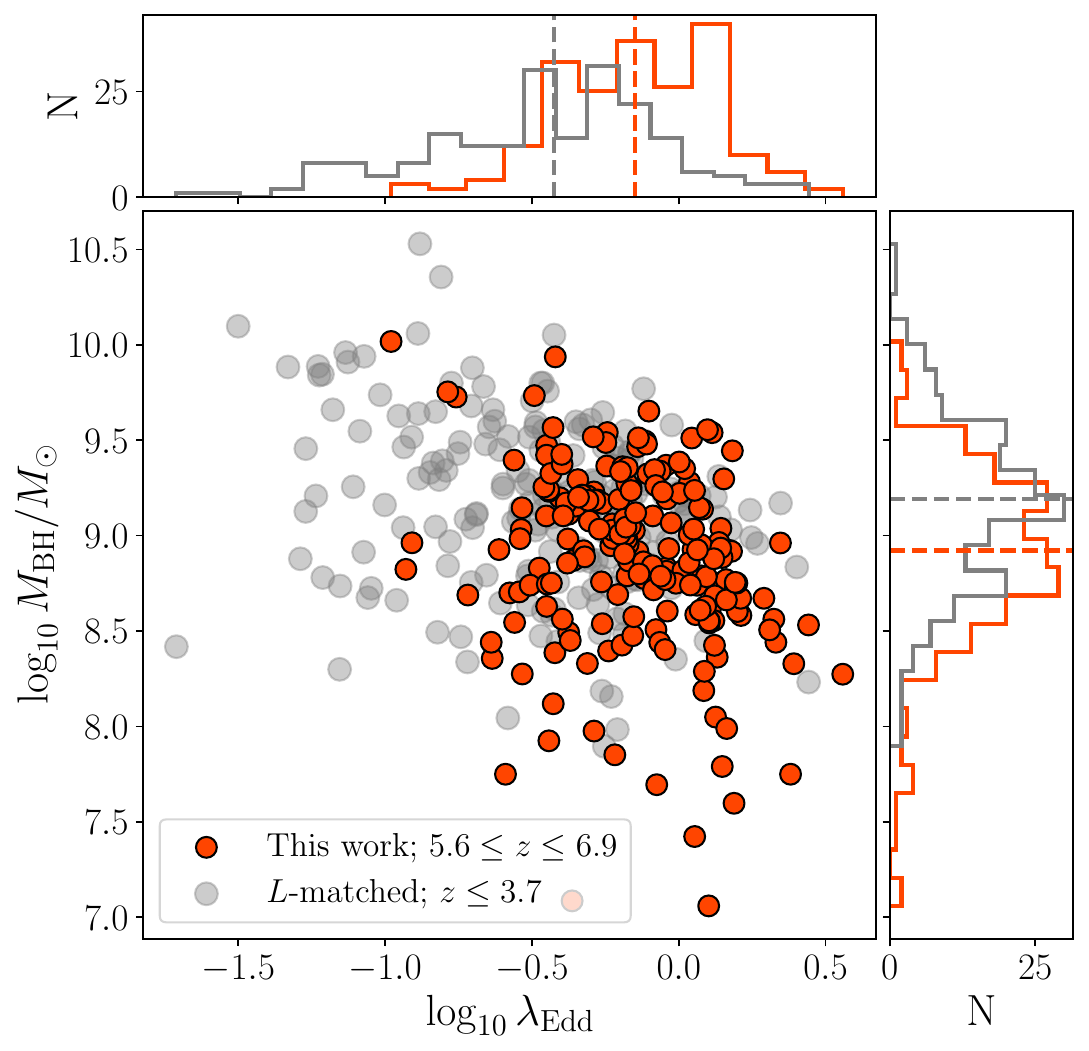}
    \centering
    \caption{The distribution of the \textit{Aether} (orange) and low-$z$ luminosity-matched (gray) sample on the $\log_{10}\Eratio$ vs $\log_{10}\mbh$ plane. The histograms on the top and right of the panel follow the same color scheme as the main panel. The median of both quasar samples is shown with a dashed line.}
    \label{fig:bhlam}
\end{figure}

\subsection{The lack of mature BH at high-$z$: Where is Population B?}\label{sec:popB}
Population B at low-$z$ is characterized by higher $\mbh$ and lower $\Eratio$ in comparison to Population A, and are implied to be more ``mature'' type 1 AGN \citep[e.g.,][]{Marziani2025}. At $z\lesssim0.8$ with matched luminosity distribution, the number of both populations of quasars is approximately equal ($f_\mathrm{Pop\,B} = 0.43\pm0.04$), while in our work the number of Pop B quasars substantially falls ($f_\mathrm{Pop\,B} = 0.10\pm0.02$), a difference of $8.3\sigma$. The lack of Pop B quasars in our sample might explain the perceived lack of accretion-driven diversity revealed by the statistical analysis conducted in Section \ref{sec:statistics}, as a majority of the quasars belong to the same population. 

To confirm this hypothesis, we perform the two-sample KS test to evaluate whether the accretion distribution across the luminosity matched samples differs. We use the spectral measurements reported in the literature to calculate $\Eratio$ of the low-$z$ sample, to prevent possible systematic biases introduced by different scaling relations or bolometric corrections. The $p$-value for the null hypothesis of the two quasar samples tracing the same underlying $\Eratio$ distribution is $p = 2.9\times10^{-11}$. This result is reflected in the higher median $\Eratio = 0.71$ of \textit{Aether} quasars, while the low-$z$ sample displays median $\Eratio = 0.38$. We perform the same test to evaluate the underlying $\mbh$ distributions of the two populations, using \cite{Vestergaard2006} $\mbh$ relation (Sec. \ref{sec:mbh}). We find $p = 2.4\times10^{-6}$, indicating that the luminosity matched samples also do not trace the same $\mbh$ distribution. Indeed, in \textit{Aether} the median $\log_{10}\mbh/M_\odot = 8.92$, while at low-$z$ the same luminosity distribution probes higher masses (median $\log_{10}\mbh/M_\odot = 9.19$). The comparisons between the $\Eratio$ and $\mbh$ distributions from this work and the comparison sample are shown in Figure \ref{fig:bhlam}.
 
A possible explanation behind the decrease in the Pop B quasars is the effect of cosmic downsizing. Cosmic downsizing is used to explain the absence of bright AGN in the local Universe ($z < 0.1$) when compared to their numbers at Cosmic Noon ($2\lesssim z\lesssim3$). Massive and evolved quasars at low-$z$ are proposed to have depleted and/or expelled the reservoir of gas accreting onto the central BH, stopping the active phase of the quasar \citep[e.g.,][]{Cattaneo1999, WangAccretion2024}, and thus ``disappearing''. A similar scenario might be present in our sample. As shown in Figure \ref{fig:bhlam}, most quasars at $z\geq5.6$ are in the process of rapid growth via increased accretion, and showcase lower $\mbh$. Instead of very high-mass SMBHs depleting their gas reservoirs in their host galaxies and disappearing, the quasars which should occupy the spectral classes of B1+, and B1++ are only now (at the time of observation) reaching higher $\mbh$ and slowing down their accretion for the first time. In the optical 4DE1 plane, quasars are migrating from Population A to Population B. 

The lack of Population B at $z\geq5.6$ may explain the puzzling evolution of their properties compared to quasars at later times. Strong outflows in the highly ionised broad emission lines, especially in \civ{}, 
have been noted to be much more frequent and faster at $z\gtrsim5$  than at $z\lesssim4$ \citep{Mazzucchelli2017,Meyer2019}. Such outflows are known to be more common in Population A quasars compared to Population B \citep{Sulentic2007,Sulentic2015,Deconto2023}. In addition, quasars at $z>5$ more frequently display BALs than those at $z<4$ \citep{Bischetti2022, Bischetti2023}; meanwhile, at later times, most BAL quasars are members of Population A \citep{Sulentic2006} and BALs are more frequent among high-accretion-rate quasars \citep{Ganguly2007}. In a qualitative sense, therefore, the disappearance of Population B explains the increased prevalence of outflows in both emission and absorption in early quasars. However, the differences in outflow properties between Population A and B quasars at low redshift are determined using quasar samples significantly fainter than ours. Sadly, no comparably large sample of luminosity-matched quasars currently exists at $z<4$ with spectra covering both \civ{} and \hb{}.

\subsection{Population xA: young and extreme quasar at high-$z$}
Since Population B is not prominent in our sample, and most of the quasars are strong accretors, we now check for the possibility of an enhanced occupancy of Population xA. Characterized at low-$z$ by their extreme accretion ($\Eratio\approx1-2$) and small $\mbh$, xA quasars are implied to be the ``youngest'' quasar population. Since we already see a decline in the number of ``mature'' Pop B quasars, one would expect an enhanced number of ``young'' quasars, possibly occupying the extreme end of Pop A more frequently. 

To evaluate the strength of Pop xA enhancement, we compare their occupancy fraction at low and high redshift using binomial distribution. In the low-$z$ sample, we find that Population xA comprises $14\pm2\%$ of all quasars, and $23\pm4\%$ of Pop A. In the \textit{Aether} sample, Pop xA represents $29\pm3\%$ of the entire dataset, and $50\pm5\%$ of the Pop A sample. Compared to the low-$z$ quasars, Pop xA is represented with substantial enhancement of $5\sigma$ in the entire population. The lower occupancy of both Pop B and enhancement in the fraction of Pop xA quasars suggests that most quasars at $z\geq5.6$ are ``young'', and accreting at rapid rates.   

We investigate whether the enhancement of Population xA quasars can be attributed to earlier cosmic epochs. We divide the quasars in our sample into three redshift bins, such that each bin spans $\Delta t \simeq 77\,$Myr of cosmic time to allow each bin to have sufficient number of quasars. The resulting redshift bins are $\Delta z_1 = (5.62 - 5.98),\,\Delta z_2 = (5.98 - 6.39),$ and $\Delta z_3 = (6.39 - 6.87)$. We again calculate the occupancy fraction of xA quasars in each redshift bin: across the entire quasar population, the extreme Pop xA represent $27\pm5\%$ in $\Delta z_1$, $21\pm4\%$ in $\Delta z_2$, and $26\pm7\%$ in $\Delta z_3$. Across Pop A quasars, xA quasars comprise $31\pm6\%$ in $\Delta z_1$, $25\pm5\%$ in $\Delta z_2$, and $28\pm9\%$ in $\Delta z_3$. These results indicate that there is no evolution across $\sim230$\,Myr of cosmic time in the representation of xA quasars in both the complete sample, as well as in Population A, despite $\sim230\,$Myr of cosmic time being larger by a factor of a $\sim100$ compared to the lifetimes of high-$z$ quasars \citep[e.g.,][]{Eilers2021,Protusova2025,Huang2026}.

\section{Conclusions}
In this work, we present an examination of the optical main sequence of 200 quasars in the redshift range $5.6\leq z\leq6.9$, observed with JWST/NIRSpec IFU in the \textit{Aether} survey. We describe in detail the spectral modeling and analysis of the quasar sample. Using the measured spectral properties, we calculate their correlations and perform the first principal component analysis of spectral properties on the first quasars. Our main results are as follows:
\begin{enumerate}
    \item We find that the broad component of Balmer lines in $\sim10\%$ of the quasars can be modeled with two Gaussians, while the majority requires the presence of a third Gaussian component. The preference for more components might suggest stronger stratification of the BLR at high-$z$, even in narrower ($1000\,\mathrm{\kms{}}\leq\mathrm{FWHM}_\mathrm{BC}\leq4000$\,km\,s$^{-1}$) broad lines. We caution, however, that at low-$z$, Balmer lines with $\mathrm{FWHM}_\mathrm{BC}\leq4000$\,km\,s$^{-1}$ are better fitted with a Lorentzian profile. This preference for a Lorentzian profile manifests in our analysis with the inclusion of very broad, low-amplitude components in $\sim10\%$ of all quasars.
    \item We find that $\sim25\%$ of the quasars show a prominent excess emission in the red wing of the \hb{} line, which is not present in the \ha{} emission profile. Their \hb{} line is better fitted with an additional inclusion of the so-called ``red shelf'', which consist of two broad \hei{} lines.
    \item We use two iron templates in the spectral modeling, the \citetalias{BorosonGreen92} template used frequently in previous studies, and the \citetalias{Park2022} template. We find lower divergence between the two iron templates than the difference between \cite{Tsuzuki2006} and the \cite{Vestergaard2001} \feii{} template, as reported by \cite{Schindler2020}. However, we emphasize that the \citetalias{BorosonGreen92} produces significantly increased $R_\mathrm{\feii{}}$ (up to $\sim30\%$) and increased FWHM(\hb{}) (up to $\sim40\%$) in the most extreme sources. 
    \item Using PCA, we investigated the main drivers behind the variance in the sample of high-$z$ quasars in the optical regime. Compared to low-$z$ \citep{BorosonGreen92,Shen2014,Wolf2020}, we do not recover the well established EV1 correlations between the relative strength of the iron emission $R_\mathrm{\feii{}}$ and FWHM(\hb{}). Instead the first principal component PC1 is driven by the anti-correlation between $R_\mathrm{\feii{}}$ and EW(\oiii{}). Similar to studies of low-$z$ quasars \citep[e.g.,][]{Zamfir2010}, we recover a significant contribution of all asymmetry indices to PC2. 
    \item Contrary to low-$z$ studies, we do not find any strong correlations between the PCs and $\mbh$ or $\Eratio$. These missing significant correlations suggest that the diversity of our high-$z$ sample is not driven by BH mass or accretion rate. Our sample is therefore more homogeneous in regards to these physical properties.
    \item We see a substantial decline in the number of Population B quasars, which are commonly interpreted as more mature with higher $\mbh$ and slower accretion rates. In the low-$z$ luminosity-matched sample, they comprise $\sim43\%$ of the sample, while in our high-$z$ sample they represent $\sim10\%$ of all quasars, when using a luminosity dependent boundary between Population A and B. 
    \item As opposed to Population B, we observe an increase in the fraction of quasars present in the extreme Population A, characterized by rapid accretion rates and relatively small $\mbh$. Population xA comprises $\sim29\%$ of the entire \textit{Aether} sample, while in out comparison sample, they occupy only a fraction of $14\%$. We do not observe any evolution with redshift in the representation of xA in the \textit{Aether} sample.
\end{enumerate}
The \textit{Euclid} mission has already increased the redshift frontier for quasars up to $z\sim7.8$ \citep{Yang2026}. The upcoming wide-field surveys conducted with LSST and \textit{Roman} will complement \textit{Euclid}, and provide discoveries of new quasars across cosmic time, with an ever widening luminosity range. With more quasar candidates discovered at $z\geq6.9$, the possibility to study the evolutionary track of quasars in the first billion years is feasible with statistical significance. 
Further decrease in the number of Population B quasars would confirm that, at $5.6\leq z\leq6.9$, we are observing the first quasars slow their accretion rates and settle into the Pop B category.

\begin{acknowledgements}
This work is based on observations made with the NASA/ESA/CSA James Webb Space Telescope. The data were obtained from the Mikulski Archive for Space Telescopes (MAST) at the Space Telescope Science Institute (STScI), which is operated by the Association of Universities for Research in Astronomy, Inc., under NASA contract NAS 5-03127 for JWST. These observations are associated with the Cycle 3 JWST program \#5645.

KP and SEIB are supported by the Deutsche Forschungsgemeinschaft (DFG) under Emmy Noether grant number BO 5771/1-1. 

EPF is supported by the International Gemini Observatory, a program of NSF NOIRLab, which is managed by the Association of Universities for Research in Astronomy (AURA) under a cooperative agreement with the U.S. National Science Foundation, on behalf of the Gemini partnership of Argentina, Brazil, Canada, Chile, the Republic of Korea, and the United States of America. 

SO and EPF acknowledge support from the JWST programs JWST-GO-4056 and JWST-GO-05645 provided by NASA through grants from the Space Telescope Science Institute, which is operated by the Association of Universities for Research in Astronomy, Inc., under NASA contract NAS5-03127.

RD acknowledges support from the INAF RF 2024 mini-grant ``The interstellar medium at high redshift'' and from the PRORIS 2025 ``COSMOWEBB''. 

R. G. and J.-T.S. acknowledge funding by the Deutsche Forschungsgemeinschaft (DFG, German Research Foundation) - Project number 518006966 - and support by the DFG under Germany’s Excellence Strategy – EXC 2121 „Quantum Universe“ – 390833306.
\end{acknowledgements}

\bibliographystyle{aa}
\bibliography{bib_highz}{}
\appendix
\onecolumn 
\section{Additional figures}\label{appendix}
\begin{figure*}[h]
    \includegraphics[width=0.92\textwidth]{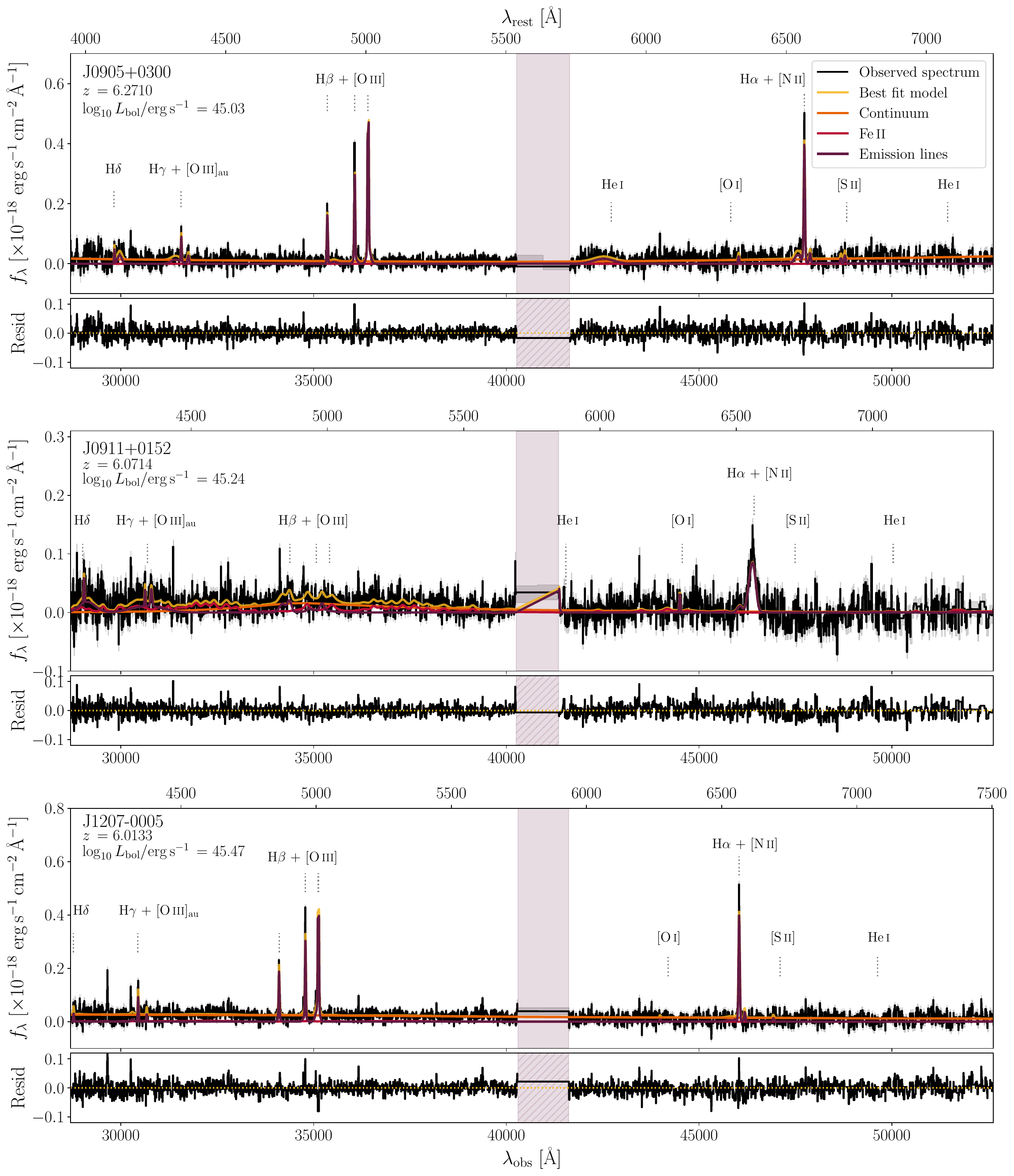}
    \centering
    \caption{The extracted and fitted spectra of the 5 objects in the \textit{Aether} sample which do not show broad emission in the \hb{} line. These objects are: J0905+0300, J1207-0005, J1209-0006, J1215-0148$_\mathrm{B}$, and J1550+4318. All except J1550+4318 were recently confirmed to be galaxies \citep{Matsuoka2026}. We include the spectrum of J0911+0152 in this figure as well, as the low SNR of the data does not display the broad component in \ha{} or \hb{} detected in the much deeper spectra of \cite{Onoue2026}. The best fit (yellow) - comprising of a power-law (orange) continuum, Fe\,{\tiny II} pseudo-continuum modeled with a \citetalias{BorosonGreen92} Fe\,{\tiny II} template (pink), and narrow + broad emission lines (purple). The shaded region marks the detector gap. The residuals are shown in the bottom panels.}
    \label{fig:notbroad}
\end{figure*}

\begin{figure*}[h]
    \includegraphics[width=0.92\textwidth]{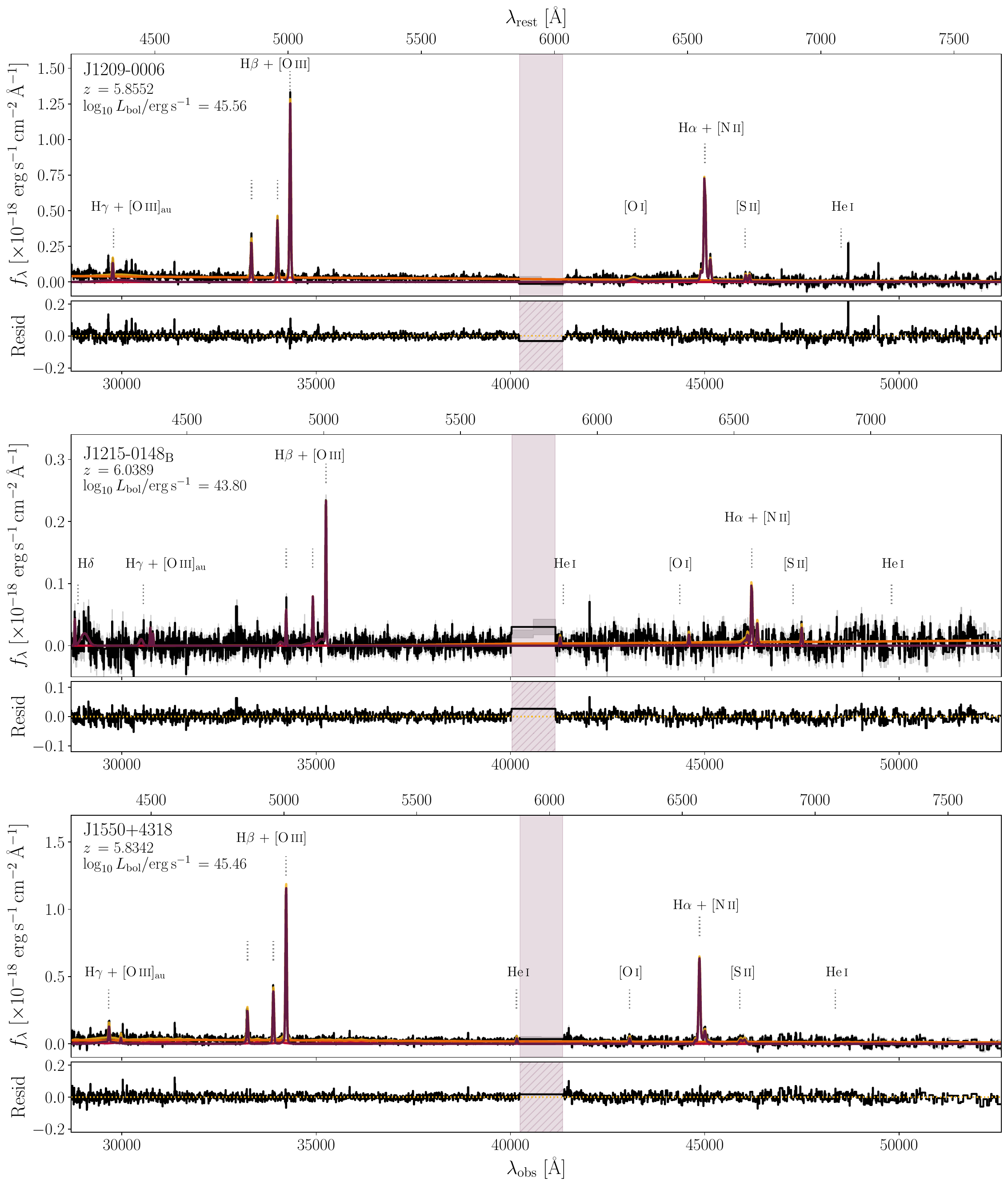}
    \addtocounter{figure}{-1} 
    \centering
    \caption{continued}
\end{figure*}

\end{document}